\documentclass[manuscript,nonacm]{acmart}
\setcopyright{none}
\acmDOI{10.1145/3856830.3876656}
\acmISBN{}
\AtBeginDocument{%
  }

\usepackage{colortbl}            
\usepackage{soul}                
\usepackage{enumitem}            

\begin{document}

\title{What AI Gives and Takes from Qualitative Researchers}
\titlenote{Accepted for publication at CHI 2027. \url{https://doi.org/10.1145/3856830.3876656}}

\author{Jose A. Guridi}
\orcid{0000-0003-0543-699X}
\correspondingauthor
\affiliation{%
  \institution{Cornell University}
  \city{Ithaca}
  \state{New York}
  \country{USA}
}
\email{jg2222@cornell.edu}

\author{Mai Ichihara}
\orcid{0009-0007-6383-2348}
\affiliation{%
  \institution{Cornell University}
  \city{Ithaca}
  \state{New York}
  \country{USA}
}
\email{mi265@cornell.edu}

\author{Jessica McClearn}
\orcid{0000-0002-1609-5257}
\affiliation{%
 \institution{Royal Holloway University of London}
 \city{London}
 \country{UK}}
 \email{Jessica.Mcclearn.2021@live.rhul.ac.uk}

\author{Daye Kang}
\orcid{0009-0003-6062-8481}
\affiliation{%
  \institution{Cornell University}
  \city{Ithaca}
  \state{New York}
  \country{USA}
}
\email{dk564@cornell.edu}

\author{Laura Cortés-Rico}
\orcid{0000-0001-7817-6012}
\affiliation{%
  \institution{Cornell University}
  \city{Ithaca}
  \state{New York}
  \country{USA}
}
\email{lc2224@cornell.edu}

\renewcommand{\shortauthors}{Guridi et al.}

\begin{abstract}
Whether and how artificial intelligence (AI) belongs in qualitative research remains contested. As five qualitative researchers, we conducted a nine-month longitudinal diary and collaborative autoethnographic study of AI in our interpretive work. Rather than simply reducing effort, AI reconfigured research practice. Our boundaries co-evolved with tool updates, uninvited AI features in everyday infrastructure, and situated conditions of support, undercutting binary choices of adoption or refusal. While some delegations alleviated procedural or linguistic barriers, others displaced the hands-on engagement that builds familiarity, interpretive judgment, and reference points for evaluation. We offer three contributions: an empirical longitudinal account of negotiating AI use and non-use from the inside; a conceptual framing of when delegation extends or displaces interpretive engagement; and practical and design contributions for preserving meaningful control, including reusable reflexive artifacts (a living tool inventory and reflection prompts) for reporting beyond static disclosures.

\end{abstract}



\maketitle

\section{Introduction}
Artificial Intelligence (AI) is changing research practice, including qualitative research~\cite{andersen2025genai,schroeder_large_2025}, but whether and how it should be integrated remains contested~\cite{jowsey_we_2025,greenhalgh_reflexive_2026,friese_beyond_2026}. AI is often framed as a way to increase research productivity, but it also introduces new risks and may displace forms of engagement that are central to interpretive qualitative methods~\cite{memmert_effort_2025,messeri_sciresearch_2024,feuston_putting_2021,jiang_supporting_2021}. Since AI adoption occurs within an academic environment that rewards scholarly productivity, with publication metrics that remain consequential for hiring, promotion, and funding decisions~\cite{myers_practical_2021}, its promise of greater efficiency becomes particularly attractive~\cite{erler_publish_2023,watermeyer_generative_2024}. Yet AI does not necessarily reduce researchers' overall workload; it can reshape research practices and intensify academic work~\cite{memmert_effort_2025,watermeyer_generative_2024,su_efficiency_2026,sun_gemini_2025}. Further, qualitative researchers' engagement with AI does not fit a simple binary of acceptance or rejection: adoption, selective use, disengagement, and refusal can coexist and shift as tools and research circumstances change~\cite{satchell_beyond_2009,baumer_importance_2015,lucero_living_2018}. This perspective directs attention to the negotiations through which researchers decide to what extent AI belongs in their practice and how those boundaries evolve over time.

Existing work has analyzed qualitative researchers' uses, tensions, and intentions around AI~\cite{schroeder_large_2025,jiang_supporting_2021,feuston_putting_2021}, however, it has focused on researchers' perspectives within a bounded task or tool, not examining how these limits take shape and transform as projects unfold. This temporal perspective matters because both AI systems and researchers' interactions with them change through use and experience~\cite{long_facilitating_2025,stollberger_capturing_2025}. To address this gap, we draw from HCI first-person and autoethnographic approaches that have been used to examine technology as it is engaged with and negotiated in situated, everyday practice, surfacing experiences, changes, and frictions that may be less visible in retrospective accounts~\cite{lucero_living_2018,jain2019autoethnography,desjardins_revealing_2018,glazko2023autoethnographic,kang_towards_2025}. We conducted a nine-month longitudinal autoethnographic study examining ourselves, as five qualitative researchers working across active research projects, to analyze and reflect on our changes in AI use, deliberate non-use, judgments, and boundaries over time.

In this paper, we use ``AI tools'' as an umbrella term for the off-the-shelf, user-facing systems documented in our practice. These include general-purpose large language model (LLM) assistants and agentic tools; specialized applications for research and workspace tasks, such as literature search and synthesis, qualitative analysis, transcription, writing, translation, and generative speech; and AI features embedded in existing software (see Appendix~\ref{app:tools}). We exclude non-AI software and custom models built by researchers, and group these systems under one label because they converge in our everyday research practice, not because they share a technical architecture.

We make three contributions that deepen HCI's understanding of qualitative researchers' situated AI practices. First, we offer an \textbf{empirical} contribution: a longitudinal account of how qualitative researchers negotiate AI use and non-use through autoethnographic practice. We show how boundaries co-evolve as tools change, how AI enters research through existing infrastructure without a deliberate adoption or refusal decision, and how disciplinary norms and available linguistic, technical, institutional, and human support shape our capacity to adopt, limit, or refuse AI. Second, we offer a \textbf{conceptual} contribution by characterizing when AI delegation extends rather than displaces interpretive engagement. We distinguish effort that can be reduced without substantially changing researchers' engagement from work whose performance contributes to familiarity, interpretation, and judgment, and we show how prior engagement and explicit articulation of criteria create the reference points needed to evaluate later AI contributions. Third, we offer \textbf{practical and design} contributions grounded in the argument that responsible control over AI requires preserving the conditions for exercising judgment. We provide reusable reflexive artifacts, including a living tool inventory, reflection prompts, and trajectory visualizations, to track and report evolving AI use beyond one-time disclosures. Taken together, we hope this work does more than report our own practices: that it opens a reflective space and calls for continued situated, longitudinal study of AI use in qualitative research as these tools rapidly develop.

\section{Related Work}

\subsection{AI in Qualitative Research}
Generative AI (GenAI) tools are increasingly used across the research process~\cite{andersen2025genai}. Recent work shows that LLM-based and reasoning systems can support substantive scientific tasks, including mathematical problem solving, computational experimentation, and the planning and execution of laboratory work~\cite{feng2026autonomousmath,woodruff2026gemini}. Much of this progress has been demonstrated in research settings where quantitative methods predominate. In qualitative research, interpretation, reflexivity, and situated judgment are part of how researchers develop understanding through engagement with their data~\cite{schroeder_large_2025}. Even so, prior work has explored LLMs in qualitative analysis, both benchmarking them against human coders and integrating them into interactive workflows~\cite{chew2023llm,xiao2023supporting,gao2024collabcoder,yan_human-ai_2024,kang_themeviz,khadar_wisdom_2025}.

Whether and how AI fits qualitative practice remains contested. Scholars have long emphasized preserving serendipity, ambiguity, and researcher agency~\cite{jiang_supporting_2021}, drawing a line between accepted uses like transcription or preliminary coding and more contested interpretive tasks~\cite{marshall_ethics_2024}. This debate has intensified around generative AI. A recent open letter rejected it in reflexive qualitative research as methodologically incongruent with positioned, subjective inquiry~\cite{jowsey_we_2025}, while others argue that fit depends on the method and mode of use, favoring critical engagement and researcher control over blanket rejection~\cite{greenhalgh_reflexive_2026,friese_beyond_2026}. Empirical studies of LLM use similarly show a mixed landscape across research stages alongside concerns about performance, privacy, data engagement, and intentional use~\cite{schroeder_large_2025}.

\subsection{Delegation, Reliance, and Deliberate Engagement with AI}

Delegating parts of research work to AI can be understood as cognitive offloading, or using external tools to reduce mental effort~\cite{risko-gilbert-2016}. Research on this practice shows a trade-off: relying on external aids can free cognitive resources, yet it can also weaken memory retention and subsequent engagement with the material~\cite{grinschgl_supporting_2022,grinschgl_consequences_2021}. Similarly, studies of knowledge workers using generative AI find that LLMs shift critical thinking toward verification, integration, and oversight~\cite{lee-criticalthink-2025}, while introducing new metacognitive demands around deciding what to delegate and how closely to monitor outputs~\cite{Tankelevitch-etal-2024}.

AI outputs can shape subsequent human judgment, though these effects depend on the system and how it is framed. In predictive decision-support systems, initial recommendations can amplify confirmation bias when they align with users' prior beliefs~\cite{rastogi-etal-2022,bashkirova_confirmation_2024}. Framing also matters, as explanations that attribute human-like minds to AI can foster perceptions of autonomous agency and obscure human responsibility~\cite{hindennach_mindful_2024}. Similar dynamics appear with LLMs. In subjective text annotation, seeing model labels can pull human judgments toward the model's suggestions~\cite{schroeder_just_2025}, while minor changes in model choice or prompting can systematically distort downstream findings~\cite{baumann_large_2025}. In conversational settings, fluent explanations can sway users to accept incorrect answers, whereas citing sources, surfacing inconsistencies, or showing persistent disclaimers helps calibrate reliance~\cite{kim_fostering_2025,bo_rely_2025}.

The timing of AI suggestions can determine whether users form an independent judgment before encountering AI-generated outputs. Human-AI decision-making research distinguishes sequential workflows, where users decide first and receive AI advice afterward, from concurrent workflows, where advice is available from the outset~\cite{tejeda_ai-assisted_2022,fogliato_who_2022}. In qualitative analysis, early AI involvement raises concerns about shaping bottom-up sensemaking, and researchers differ on the preferred order of assistance: some value an AI-assisted exploratory pass, while others prefer using AI to check or extend their own coding~\cite{feuston_putting_2021,schroeder_large_2025}, a sequential pattern operationalized by tools like Cody that generate suggestions from manual annotations~\cite{cody2021}. Similar stage-dependent preferences appear beyond coding, with desired AI involvement also varying across stages of writing~\cite{reza_co-writing_2025}.

To address these challenges, researchers have explored designing AI interactions that require more deliberate engagement. While such interventions can reduce over-reliance on AI suggestions, users often experience them less favorably due to the extra effort involved~\cite{Bucinca-etal-2021}. Similarly, partial and contrasting explanations that prompt active scrutiny can curb over-reliance or strengthen subsequent unaided decision-making~\cite{de_jong_cognitive_2025, bucinca_contrastive_2025}, and studies of conversational LLMs link lower over-reliance to careful task comprehension and fine-grained engagement rather than repeated deference to the model~\cite{liu_behavioral_2026}. Related design work operationalizes this idea through friction. Productive friction intentionally slows interaction when reflection on values and potential harms is needed~\cite{sinlapanuntakul_developing_2026}, and seamful design surfaces consequential system limitations and uncertainties instead of hiding them behind frictionless interfaces~\cite{Ehsan-seamfuldesign}.  

\subsection{Situated AI Adoption and Changing Research Practice}
Technology adoption is not a one-time choice between use and non-use. Situated, practice-oriented accounts show that technologies acquire meaning through their use in particular contexts, as people adapt and reconfigure them within ongoing use~\cite{suchman2007human,orlikowski2000using}. HCI research on non-use treats refusal, selective use, and disengagement as meaningful forms of engagement with technology rather than failed adoption~\cite{satchell_beyond_2009,baumer_importance_2015}. These boundaries can change over time: people may adopt, abandon, return to, or restrict technologies as their circumstances and judgments change~\cite{lucero_living_2018}. Further, technology use can reshape the practices into which a tool is incorporated. Hayles' account of `technogenesis' describes human cognition and technical media as developing in relation to one another, while her later work on cognitive assemblages emphasizes how thinking processes can be distributed across human and technical actors~\cite{hayles_how_2012,hayles_can_2019}. Such perspectives shift attention from technology adoption to how it is placed within practice and is continually negotiated.

Whether researchers can adopt, limit, or refuse AI is also shaped by uneven material and institutional conditions. Research on GenAI in higher education identifies differences in cost, infrastructure, AI literacy, and institutional policy as sources of unequal access and use~\cite{jamal_eddine_systematised_2026}. Academic institutions also vary in the guidance, infrastructure, and support they provide researchers navigating rapidly changing AI systems~\cite{liu_institutional_2024}. These differences intersect with existing inequalities in academic work. Researchers writing in English as an additional language already face additional time and effort in scientific communication~\cite{amano_manifold_2023}. AI can reduce some of this linguistic burden, while AI suggestions can also pull writing toward dominant linguistic and cultural conventions~\cite{gonulal_span_2026, agarwal_ai_2025}. Adoption and refusal, therefore, carry different costs depending on the resources and forms of support available to researchers.

Prior work has largely examined AI capabilities, researcher perceptions, and how interaction designs affect reliance, typically through bounded tasks or retrospective accounts. Far less is known about how research practices evolve through sustained use and deliberate non-use: how researchers revise boundaries around AI as projects unfold, what work is displaced, and how those shifts affect their ability to evaluate subsequent AI outputs. To examine AI use and deliberate non-use as an evolving practice, we conducted a nine-month longitudinal study with five qualitative doctoral researchers working across active projects, drawing on diary studies and collaborative autoethnographic practices.

\section{Methodology}
We conducted a nine-month longitudinal study drawing on diary-study methods~\cite{hyers_diary_2018} and collaborative autoethnographic practices~\cite{chang_collaborative_2016}. The five co-authors held three roles simultaneously: researchers conducting ongoing qualitative projects, participants documenting their own practices, and co-researchers collectively interpreting shared and divergent experiences. While prior work has offered rich accounts of AI in qualitative research through interviews, surveys, and bounded tool evaluations~\cite{jiang_supporting_2021,feuston_putting_2021,schroeder_large_2025}, the tacit and evolving processes through which AI shapes interpretation and judgment are difficult to capture solely through retrospective accounts or external observation. Examining AI use from within our own ongoing projects surfaced the reasoning, uncertainties, and trade-offs underlying our engagement. Pairing this insider vantage point with longitudinal diary documentation enabled us to trace how our workflows and boundaries around AI shifted as our projects, research capabilities, and available tools evolved~\cite{blaynee2016collaborative,jarrahi2021digital}. Specifically, this design captured not only \textit{what} we (un)intentionally used AI for~\cite{lenharo_is_2026}, but also \textit{when} we engaged with different tools across research stages and \textit{why} we chose to delegate or decline particular tasks.

As qualitative researchers, we encounter interpretive engagement with AI from the inside, as part of our own analytic practice, and our methodological training gives us a vocabulary for articulating that experience. Our positionality as PhD students (\S\ref{sec:pos}) further made us attentive both to how AI shaped the conduct of research and to how it affected the process of becoming researchers. Working collaboratively across diverse disciplines, backgrounds, and normative stances toward AI, in turn, helped us examine how perceived benefits, risks, and boundaries varied across research contexts. Treating these situated perspectives as analytic resources, we used sustained collective discussion to question individual interpretations and hold our reasoning accountable to co-researchers with different epistemological commitments and levels of AI engagement~\cite{mcclearn2025reflexivity,mcdonald2026performing}.

\subsection{Data Collection: Diary Documentation and Tool Inventory}
Data collection drew on individual reflexive diaries, a shared tool inventory, and reflexive group conversations across a primary study running from a December 2025 kickoff meeting through August 2026, with active documentation from January 2026, plus selected AI updates from August to November 2026. Each researcher anchored their documentation in one active qualitative research project, combining broad tracking via the tool inventory with selective depth on moments of AI use and deliberate non-use. We chose not to keep an exhaustive log of every interaction~\cite{lewis2023doodle}, as doing so risked burdening researchers or reshaping the practice we sought to observe. Instead, we focused on consequential episodes, including friction, failure, surprise, and unexpectedly smooth successes that challenged initial expectations.

\begin{figure*}
    \centering
    \includegraphics[width=1\linewidth]{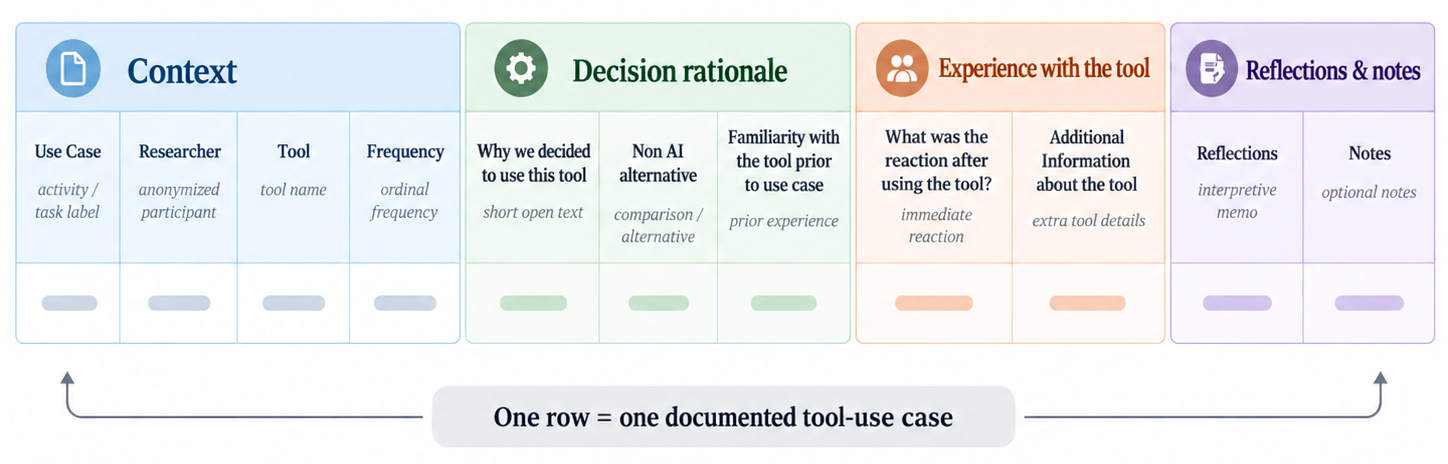}
    \caption{Tool Inventory}
    \Description{A schematic overview of the shared tool inventory used to document researchers' AI-tool use. Each row represents a documented tool use case. The inventory records four groups of information: context, including the use case, researcher, tool, and frequency of use; decision rationale, including why the tool was used, the non-AI alternative, and prior familiarity with the tool; experience with the tool, including the researcher's reaction after use and additional information about the tool; and reflections and notes, including interpretive reflections and optional notes. The figure shows the structure and types of information recorded, not actual participant data.}
    \label{fig:toolinventory}
\end{figure*}

The shared tool inventory recorded AI tools consciously used and incidentally encountered in unexpected scenarios across research stages (see Figure~\ref{fig:aipipeline}). Each entry logged the use case, researcher, tool\footnote{Platform names refer to documented AI functions rather than baseline features; for instance, automated transcription in Zoom rather than videoconferencing itself.}, frequency, rationale, displaced non-AI alternatives, prior familiarity, immediate emotional reaction, and interpretive reflection (Figure~\ref{fig:toolinventory}).\footnote{We provide a reusable \href{https://docs.google.com/spreadsheets/d/15lK3Ax9zGgRTjRdnldnVL_gpU9RVnGJjzk2Y0BPJ3Oc/edit?usp=sharing}{Google Sheets template} based on the inventory used in this study.} We also kept a dated journal in a shared digital document that housed the study protocol, collective meeting notes, and a running ``Reflections / Key Learnings'' synthesis section. Guided by reflection prompts covering before, during, and after use in their own voice, researchers wrote entries ranging from periodic summaries to incident vignettes without forced standardization, using a freer style than the structured tool inventory allowed.

\subsection{Reflexive Conversations and Data Analysis}

Our analysis proceeded concurrently with data collection, anchored in group reflexive conversations held over Zoom from December 2025 through August 2026. Meetings began biweekly and became more frequent as the study progressed; some were recorded and transcribed, while the remainder were captured through collaboratively written notes. Drawing on Braun and Clarke's reflexive thematic analysis~\cite{braun2019reflecting}, these conversations served as both study material and sites of collective sensemaking. Reviewing transcripts and meeting notes alongside diary entries and the shared tool inventory, we brought episodes from ongoing projects to compare experiences, examine individual assumptions, surface disagreements, and test interpretations against colleagues' differing perspectives~\cite{garcia2019expanding}. We also used cross-reflection and memoing, reading one another's materials and writing responses to inform subsequent discussions. These exchanges periodically shaped our documentation and practice; for example, we added the ``AI in the wild'' category to the tool inventory after encountering uninvited AI features in existing research software, and discussions sometimes shifted how we approached AI in our own work, with those changes captured in later diary entries.

Analysis continued through collaborative writing, which we treated as an active stage of thematic refinement~\cite{braun2006using}. Working in a shared draft, we articulated patterns across our experiences while commenting on and revising one another's interpretations. When disagreements or ambiguities surfaced during discussion or writing, we returned to the diaries, transcripts, meeting notes, and tool inventory to reexamine the evidence, splitting and reframing emerging themes or preserving divergent positions rather than forcing consensus. Complementing this thematic account, we reconstructed dated longitudinal trajectories to trace how shifts in tools, project stages, and research practices unfolded over time. These trajectories were built by cross-referencing our study records, including meeting transcripts, diary entries, and the tool inventory, and were subsequently reviewed and updated by each researcher for accuracy.

\subsection{Ethical Considerations and AI Use}
Each researcher's underlying project received appropriate institutional ethical approval. Because our longitudinal study drew on collaborative autoethnographic practices, the five co-authors retained full control over how their own experiences were documented and represented, while collective interpretation allowed individual accounts to be questioned and contextualized through mutual reflection~\cite{lapadat2017ethics}.

As an additional layer of reflexivity and transparency, we also document how AI was used in producing this paper. We used AI tools to transcribe research meetings, locate specific quotes or notes within those transcripts, and identify potentially relevant literature that we then located and verified manually. We also used AI to generate figures from author-provided data and specifications, directing and iterating on their design ourselves. Thematic analysis and our empirical claims were developed entirely through our collective process without AI. During drafting and revision, some co-authors used LLM assistants to edit and condense author-written text, explore alternative ways of organizing the findings, and refine how our contributions engaged prior literature. We treated all outputs as provisional suggestions, reviewing, rewriting, and taking full responsibility for what was incorporated. Across these activities, AI use was shaped by differences in tool access as well as personal and institutional constraints, which we discuss throughout the paper.

\subsection{Positionality}
\label{sec:pos}
Positionality was integral to how we generated and interpreted our material. We maintained individual positionality statements and used our collective discussions and writing to surface how our backgrounds, methodological commitments, and AI practices shaped both our experiences and our interpretations. Collectively, we are qualitative doctoral researchers across Information Science, Global Development, and Information Security, with research spanning HCI, AI governance, development studies, security and privacy, and socio-environmental justice. Although affiliated with comparatively well-resourced institutions in the Global North, most of us were born and previously trained elsewhere; four of us are women, and two are native English speakers. During the study, each author followed a distinct ongoing qualitative project, with approaches to AI ranging from daily use to deliberate restraint. Table~\ref{tab:researchers} summarizes each researcher's positionality.

\begin{table*}[ht]
\caption{Researcher positionality.}
\label{tab:researchers}
\Description{The first column lists the researcher IDs. The second gives each researcher's name and affiliation and describes how their background shapes their perspective on AI. R1, R2, R3, and R5 are affiliated with Cornell University in the United States. R4 is affiliated with Royal Holloway University of London in the United Kingdom. R1 (Jose A. Guridi) was born in Chile and considers language and regional biases. R2 (Mai Ichihara) was born in the United States and asks whose expertise AI may privilege and which social and environmental costs it may obscure. R3 (Daye Kang) was born in South Korea and draws on experience studying research workflows and designing an AI tool for thematic analysis. R4 (Jessica McClearn) was born in the UK and considers risks to people affected by conflict and violence. R5 (Laura Cortés-Rico) was born in Colombia and examines how digital technologies redistribute power.}

\small
\renewcommand{\arraystretch}{1.08}
\setlength{\tabcolsep}{5pt}

\begin{tabular}{
@{}>{\raggedright\arraybackslash}p{1cm}
>{\raggedright\arraybackslash}p{\dimexpr\textwidth-1cm-2\tabcolsep\relax}@{}
}
\toprule
\textbf{ID} & \textbf{Researcher Positionality} \\
\midrule

\textbf{R1} &
\textbf{Jose A. Guridi} \textit{(Cornell University, United States)}\newline
Born in Chile, he is a qualitative researcher working at the intersection of AI governance and human--AI interaction. His prior experience as an AI governance practitioner shapes how he evaluates systems that he now both studies and uses as a researcher. Spanish is his first language, and much of his research material is in Spanish, while many of the AI tools he encounters are predominantly oriented toward English. His experience across Latin American and U.S. research and policy contexts also shapes his attention to gaps and biases in these systems. \\

\addlinespace[5pt]

\textbf{R2} &
\textbf{Mai Ichihara} \textit{(Cornell University, United States)}\newline
Born in the United States, she is a qualitative researcher in Development Studies whose work spans food systems, human geography, and rural development. Her research on how metrics and forms of expertise shape food system transformation makes her attentive to how AI may privilege dominant narratives and disciplines while obscuring social and environmental costs. She approaches AI with both curiosity about its practical value for social scientists and caution about its influence, particularly on early-career researchers. \\

\addlinespace[5pt]

\textbf{R3} &
\textbf{Daye Kang} \textit{(Cornell University, United States)}\newline
Born in South Korea and trained in design, she is a qualitative researcher whose work sits at the intersection of HCI, human--AI collaboration, and data. She has studied researchers' tool-mediated workflows and designed an AI-supported thematic analysis system, positioning her as both a designer of and participant in the practices examined in this study. She also has prior experience with autoethnographic methods. \\

\addlinespace[5pt]

\textbf{R4} &
\textbf{Jessica McClearn} \textit{(Royal Holloway University of London, United Kingdom)}\newline
Born in the UK, she is an ethnographer whose work examines the social foundations of security and privacy practices among people living in at-risk settings. Her extensive research with populations affected by conflict and violence shapes her attention to the harms that technology use can create in such contexts. \\

\addlinespace[5pt]

\textbf{R5} &
\textbf{Laura Cortés-Rico} \textit{(Cornell University, United States)}\newline
Born in Colombia and trained in electrical engineering, she now studies the humanitarian dimensions of technology. Her research examines memory, technological design, and sound through a socio-environmental justice lens, using ethnographic and participatory design methods. Her attention to the ways digital technologies redistribute power shapes her interpretation of AI's entry into research practice. \\

\bottomrule
\end{tabular}
\end{table*}

\section{Findings}
\label{sec:findings}

Examining our research practices from within, we found that AI involvement rarely settled into fixed choices of use or non-use. Instead, AI tools and our practices co-evolved through the interplay of three dynamics: how AI entered our workflows, how far we could evaluate its contributions, and how delegating tasks altered the engagement through which we built knowledge and formed our own judgment.

We organize our findings around these three dynamics (summarized in Table~\ref{tab:findings-summary}). In Section~\ref{sec:use}, we map our selective uses and deliberate limits, showing how uninvited features, unsolicited assistance, and three longitudinal trajectories (across models, within a single tool, and across research stages) reshaped our boundaries over time. In Section~\ref{sec:risks}, we move beyond obvious hallucinations to examine the harder-to-detect risks of a plausible and accommodating collaborator: authentic evidence that could still mislead us, fluent exchanges where our scrutiny lagged, and the prior engagement that made evaluation possible. Finally, in Section~\ref{sec:gives}, we trace how AI expanded what we could pursue without reducing our effort when delegation extended or displaced interpretive work, including disagreements we left unresolved, and how available support shaped the value of AI assistance.

\begin{table*}[ht]
\caption{Summary of findings}
\label{tab:findings-summary}
\Description{The two columns pair section numbers with nine findings grouped under three themes. First, researchers adjusted their boundaries for AI use as tools evolved, sometimes encountering AI features they had never chosen to use. Second, fluent AI responses could misrepresent genuine evidence. Researchers found it easier to assess those responses when they had first developed their own interpretation. Third, AI expanded what researchers could pursue without necessarily reducing their workload. Delegating tasks could deepen or displace the hands-on engagement through which researchers developed judgment. The value of AI assistance also depended on what other support was available.}
\small
\renewcommand{\arraystretch}{1.15}

\begin{tabular}{
@{}>{\raggedright\arraybackslash}p{1.35cm}
>{\raggedright\arraybackslash}p{\dimexpr\textwidth-1.35cm-2\tabcolsep\relax}@{}
}
\toprule
\textbf{Section} & \textbf{Finding} \\
\midrule

\multicolumn{2}{@{}l}{
\textbf{\S~\ref{sec:use}\quad AI use, non-use, and evolving boundaries}
} \\
\addlinespace[3pt]

\S~\ref{sec:use-intentional} &
\textbf{Researchers drew different boundaries around where AI belonged in qualitative research practice.}
Literature search, data preparation, reading and synthesis, and writing were the most common uses, while data collection saw little use and qualitative analysis remained limited. Deliberate limits reflected difficulties evaluating outputs, a desire to remain engaged with particular tasks, and privacy or institutional constraints. \\

\addlinespace[5pt]

\S~\ref{sec:use-uninvited} &
\textbf{Choosing not to adopt or limiting AI did not fully determine the involvement researchers encountered.}
AI features appeared inside already-adopted tools and research infrastructure without a new adoption decision, third-party connectors obscured which systems were active, and assistance could exceed its intended role within an interaction, undercutting the assumption of an explicit moment of refusal. \\

\addlinespace[5pt]

\S~\ref{sec:trajectories} &
\textbf{AI tools and research practices co-evolved over time.}
Contrasting trajectories show how model updates, new interfaces, usage limits, peer examples, and shifting expectations reshaped workflows across models, within a single tool, and across research stages. \\

\addlinespace[8pt]

\multicolumn{2}{@{}l}{
\textbf{\S~\ref{sec:risks}\quad The risks of the plausible and accommodating collaborator}
} \\
\addlinespace[3pt]

\S~\ref{sec:risks-evidence} &
\textbf{Authentic evidence could still be misleading.}
AI could misattribute claims across cited sources, introduce unsupported connections, fail requested ranking criteria, or remove context from real papers and interview material, making source verification alone insufficient for evaluating its outputs. \\

\addlinespace[5pt]

\S~\ref{sec:risks-interaction} &
\textbf{Fluent and accommodating AI interactions could sustain a sense of progress while complicating scrutiny.}
Conversational momentum encouraged continued iteration before previous outputs were fully processed, while AI tended to follow rather than question the direction of the exchange. \\

\addlinespace[5pt]

\S~\ref{sec:risks-role} &
\textbf{AI was easier to evaluate when researchers had first developed an independent reference point.}
Responding to existing drafts or arguments gave researchers a stronger basis for evaluating AI than asking it to generate work from the outset, though prolonged iteration could still dull critical distance toward a model's phrasing and reasoning. \\

\addlinespace[8pt]

\multicolumn{2}{@{}l}{
\textbf{\S~\ref{sec:gives}\quad Reconfiguring research effort, engagement, and support}
} \\
\addlinespace[3pt]

\S~\ref{sec:gives-labor} &
\textbf{AI expanded what researchers could pursue without necessarily reducing overall effort.}
It lowered procedural barriers and enabled further exploration of otherwise impractical tasks, while also generating additional work through verification and repeated consultation. \\

\addlinespace[5pt]

\S~\ref{sec:gives-removes} &
\textbf{Delegation could either extend or displace the engagement through which qualitative researchers developed understanding and judgment.}
Contrasting uses in coding, literature search, and writing show that the consequences of delegation depended on whether AI bypassed hands-on inquiry or prompted researchers to make their criteria explicit, with co-authors maintaining unresolved disagreements over where to draw this boundary. \\

\addlinespace[5pt]

\S~\ref{sec:gives-resources} &
\textbf{The value of AI assistance depended on the support and alternatives available in a given situation.}
AI could partially compensate for language barriers, translation needs, temporary gaps in feedback, or unfamiliar expertise, though its use was shaped by practical access and it was not equivalent to the human support it supplemented. \\

\bottomrule
\end{tabular}
\end{table*}

\newpage
\subsection{AI Use, Non-Use, and Evolving Boundaries}
\label{sec:use}
\subsubsection{Intentional Use and Deliberate Limits}
\label{sec:use-intentional}

\begin{figure*}[ht]
    \centering
    \includegraphics[width=1.0\linewidth]{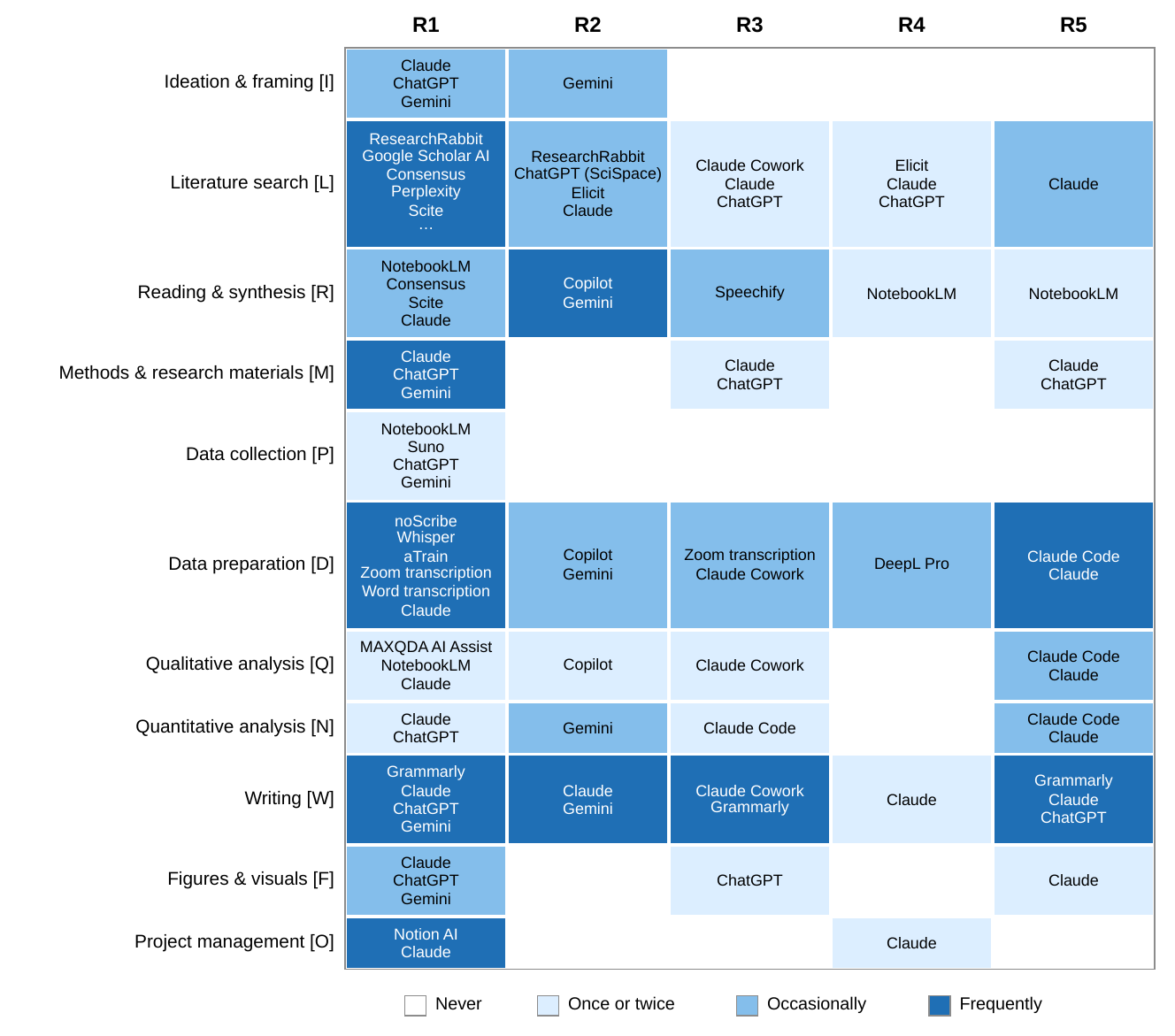}
    \caption{Intentional use of AI tools and features across researchers and research activities during the primary study period. Labels identify the relevant tools or functions, and shading indicates reported frequency of use. Multipurpose platforms are represented through the documented function (e.g., Zoom transcription). See Appendix~\ref{app:tools} for tool categories, model versions, and additional tools. }
       \Description{An 11-by-5 matrix showing five researchers' self-reported intentional AI use across research activities. Rows represent stages and activities of the research process, from ideation and framing through project management, and columns represent researchers R1 through R5. Cell color encodes frequency of AI use: white indicates never, light blue once or twice, medium blue occasionally, and dark blue frequently. For cells where AI was used, the names of the reported AI tools are written inside the cell. The matrix shows substantial variation across researchers and activities, with particularly frequent use of AI in literature search, data preparation, and writing for some researchers, while several researchers report no AI use in activities such as data collection and project management.}
    \label{fig:aipipeline}
\end{figure*}

Figure~\ref{fig:aipipeline} provides an overview of our intentional AI use across the qualitative research process, from ideation and framing to writing. The mapped tools span distinct technologies, including speech-to-text, neural translation, citation-graph recommenders, general-purpose LLMs, and agentic tools (detailed by AI type, disclosed models, and research stage in Appendix~\ref{app:tools}). Even in aggregate, we drew different boundaries around where AI belonged rather than following a common adoption path: R1 used AI across the entire process, whereas R4 did so selectively and only occasionally. Beyond this intentional use, we also documented ``AI in the wild,'' referring to ambient AI features that appeared uninvited across everyday digital platforms.

As shown in Figure~\ref{fig:aipipeline}, all five researchers reported AI use in literature search, data preparation (such as transcription and translation checking), reading and synthesis, and writing. Writing was frequently reported for four of us but limited to grammar checks for R4. Data collection was the clearest point of non-use, with four of us never using AI and R1 doing so only once or twice. Qualitative analysis saw only limited experimentation, with no researcher reporting frequent use.

Deliberate non-use reflected difficulties evaluating outputs, a desire to remain engaged with particular tasks, and privacy or institutional constraints. When working in unfamiliar or complex domains, we often avoided AI because we lacked the baseline knowledge needed to judge whether the outputs were useful or accurate. R4 described avoiding AI for literature discovery on a new topic for this reason:

\begin{quote}
    I need to know that I have enough knowledge myself and to have, like, a confident level to be able to think, okay, this actually is a plausible answer or suggestion that it's given me, or this is really off or this doesn't exist. [...] With a completely new topic, I would probably opt to not use it at all because I can't even critically assess if this is gonna build on my knowledge; it might just be pulled from the sky, you know?~(R4)
\end{quote}

\noindent Deliberate limits also reflected a desire to remain engaged with tasks we saw as central to learning and interpretive work, a dynamic we examine in greater depth in Section~\ref{sec:gives-removes}. R2, for example, restricted AI writing tools to final stage editing rather than drafting because ``\textit{it would have hindered my learning had I just decided to copy-paste it}''~(R2). In other cases, privacy obligations toward participants, the sensitivity of qualitative data, and institutional policies narrowed which tools and tasks we considered appropriate, contributing to near-total non-use in data collection and cautious boundaries around interview material.

\subsubsection{Uninvited AI and Unsolicited Assistance}
\label{sec:use-uninvited}
Limiting or avoiding AI did not fully determine our actual engagement with it. Although we set out to document deliberate AI use, our diaries and discussions repeatedly surfaced AI features appearing in software we had adopted without them. We came to describe this as AI ``creeping'' into existing research infrastructure, turning it into an uninvited collaborator. Having to add an ``AI in the wild'' category mid-study showed us that infrastructural entry fell outside binary categories of adoption and non-use, and that monitoring AI involvement requires dynamic inventories that adapt as platforms change. R4 reflected on encountering these features in her day-to-day research:

\begin{quote}
    Whether it be emails, data storage, Google Suite, Adobe, or other software, there was often an AI summary, writing assistant, or another AI feature. This heightened my awareness to consider what of my personal or research data is being used to train these features and whether I want these features or not. Do I have a choice or not? AI creeping into products eases adoption for researchers in some ways, as they are tools I am used to using, but it also makes me reevaluate what platforms I want to work on.~(R4)
\end{quote}

\noindent Beyond everyday productivity software, we encountered similar features in academic library interfaces and publishing platforms. More concerning than visible interface additions, these shifts created uncertainty about background data processing and model training on platforms we had chosen specifically for security or institutional alignment. As R4 noted regarding sensitive participant data:

\begin{quote}
    The participants I work with have a lot of security and privacy needs, and I've picked particular platforms because they are more secure or they're aligned with my institution. And now that there is AI training on it in the background, and it's kind of unclear to what extent that's being used, it's, yeah, definitely a bit unnerving.~(R4)
\end{quote}

\noindent Because AI entered existing infrastructure without an explicit adoption decision, it forced us to revisit earlier storage and platform choices and undercut the assumption that we always face a clear moment of refusal. We encountered a similar lack of visibility even inside AI platforms we had intentionally adopted. Through connectors and third-party integrations, such as using SciSpace within ChatGPT or linking tools like Elicit and Consensus, it became difficult to track whether the general-purpose AI or an external connector was acting, which integrations remained active across sessions, and how their respective terms of service and policies interacted.

Even when we intentionally initiated an interaction, AI tools sometimes overstepped the boundaries we set, producing unsolicited contributions that crossed into work we preferred to keep for ourselves. As noted earlier, R2 tried to avoid AI for substantive intellectual writing, yet still received unprompted next-step guidance and draft text:

\begin{quote}
    I came across a problem that I did not ask it to write anything for me. I did not want to be tempted with actual finished writing, but it knew that I was trying to write, like, a literature analysis. [...] I was determined to write everything myself.~(R2)
\end{quote}

\noindent Across these infrastructural and interactional encounters, maintaining boundaries required ongoing attention rather than a single decision to adopt or refuse. Whether AI crept into familiar software, persisted through opaque connectors, or overstepped its intended role during intentional use, our stated limits did not fully govern its involvement in our work.

\subsubsection{Co-evolution of AI Tools and Research Practices}
\label{sec:trajectories}

Rapid updates to AI models and tools continually reshaped the boundaries we tried to maintain. These shifts were driven not only by changing capabilities, usage limits, and subscription tiers, but also by our own growing familiarity as we experimented with tools, moved across project stages, and recalibrated our expectations. Tools and research practices thus co-evolved over time. To trace how this interplay unfolded, we present three trajectories: navigating multiple models and subscriptions in writing, conducting a focused literature search centered on one primary tool, and gradually expanding a single model across research stages.

\begin{figure}[p]
    \centering
    \includegraphics[width=\linewidth,height=0.92\textheight,keepaspectratio]{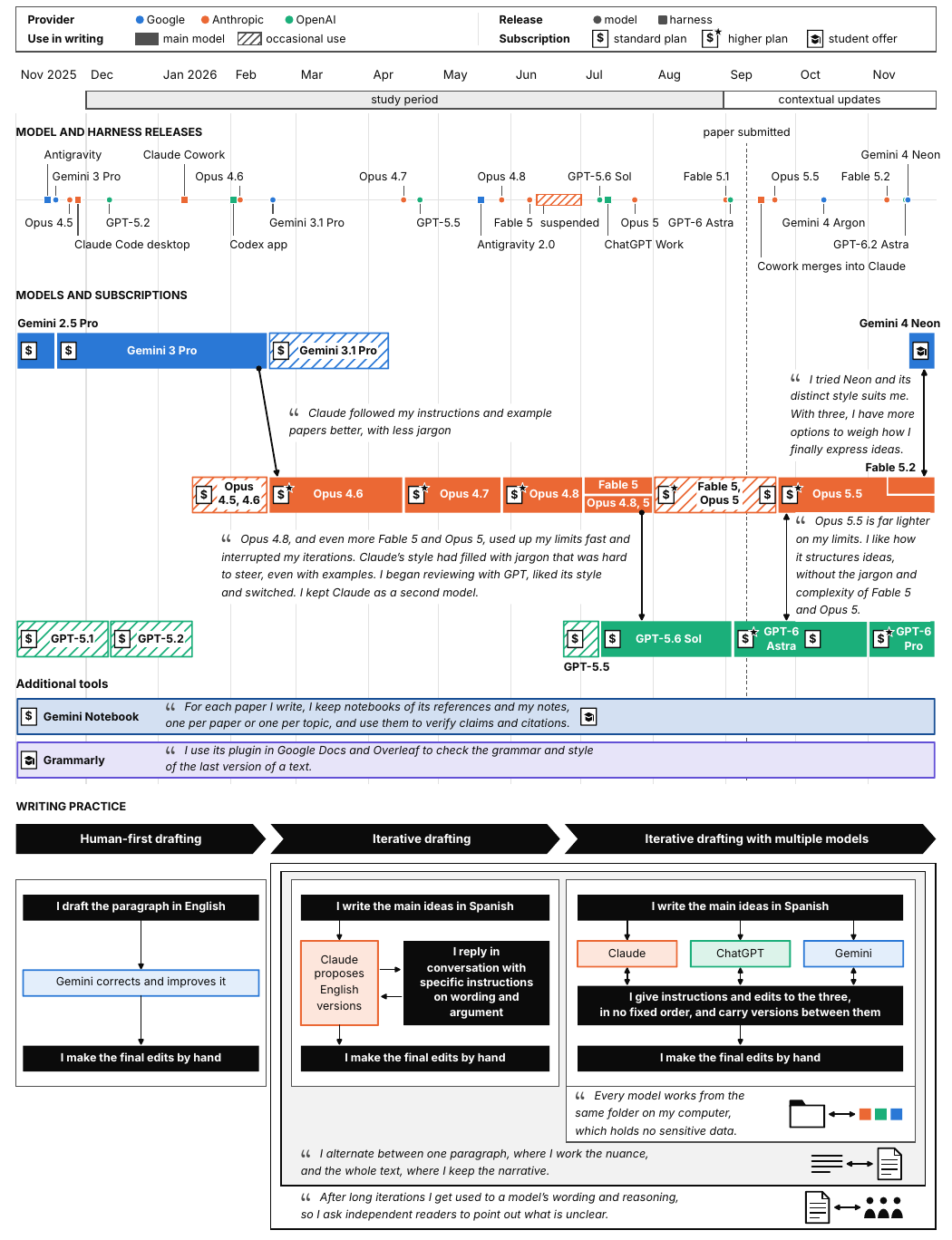}
    \caption{R1's writing trajectory with AI across the primary study period (December 2025 to August 2026) and subsequent contextual updates through November 2026.}
    \Description{A vertical four-part timeline from November 2025 to November 2026 showing R1's AI-assisted writing trajectory. A legend at the top identifies provider colours (blue for Google, orange for Anthropic, green for OpenAI), markers for model releases (circles) and harness releases (squares), bar styles for main writing use (solid) and occasional use (hatched), and subscription tiers (standard plan, higher plan, and student offer), along with a marker separating the primary study period from later contextual updates. The first section plots model and harness releases along a timeline, from Gemini 3 Pro in November 2025 to Gemini 4 Neon in November 2026, with a dashed line marking the original paper submission on September 10th, 2026. The second section shows horizontal bars per provider with directional and two-headed arrows noting reasons for switching or combining models across writing phases. The third section lists two ongoing supporting tools, Gemini Notebook for checking claims and citations and Grammarly for final proofreading. The fourth section diagrams three stages of drafting practice—human-first drafting, iterative drafting, and multi-model iterative drafting—alongside icons for three accompanying practices: using a shared folder across models, alternating between paragraph-level and full-text checks, and consulting independent readers on unclear passages.}
    \label{fig:trajectory-r1}
\end{figure}

R1's writing trajectory shows how new model releases and growing familiarity became difficult to separate (Figure~\ref{fig:trajectory-r1}). Initially, R1 drafted paragraphs in English and used Gemini to revise them. In February 2026, R1 turned to Claude, finding that it followed instructions more closely, and shifted to iterative drafting by writing core ideas in Spanish and steering English versions through conversation. By mid-2026, feeling that newer Claude releases introduced heavier jargon while exhausting usage limits faster, R1 began moving toward ChatGPT. Rather than simply swapping one tool for another, R1 started iterating across multiple models and interfaces while still making final edits by hand. Experiencing these shifts across releases also sharpened R1's judgment about what to delegate and what still required human oversight. Because prolonged exchanges dulled sensitivity to model phrasing, R1 alternated between paragraph-level and full-text checks and relied on independent human readers to catch unclear wording. R5 experienced a related shift, driven less by model updates than by gradual changes in her own writing: while using AI to polish her prose, she noticed she was absorbing the tool's style as much as shaping it, prompting her to switch to a model that felt blunter in its critique and less sycophantic.

\begin{figure*}[tp]
  \centering
  \includegraphics[width=\textwidth]{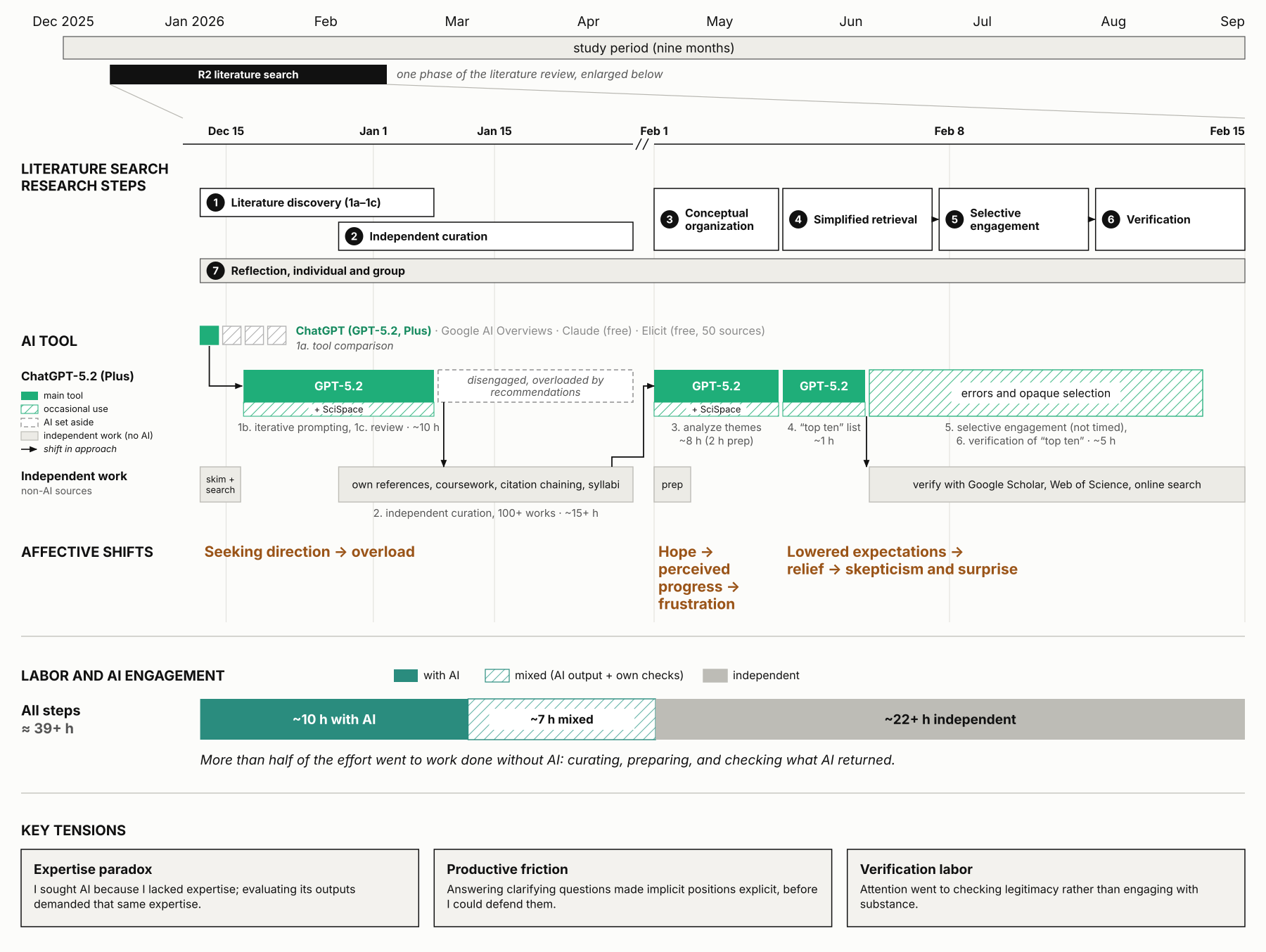}
  \caption{R2's literature search trajectory using primarily one AI model throughout this research phase (late Dec 2025–mid-Feb 2026). \textit{Note:} Hours are rough estimates of R2's labor based on logged AI use; affective responses are qualitative. February is shown at about five times the scale of December–January (marked //). Bar positions are approximate.}
  \Description{A multi-part timeline of R2's AI-assisted literature search phase from mid-December 2025 to mid-February 2026, enlarged from a top bar representing the nine-month study period (December 2025 to September 2026). The enlarged timeline has a scale break before February 1 and is organized into five horizontal sections. The first section, Research Steps, maps seven steps: (1) literature discovery (1a--1c), (2) independent curation, (3) conceptual organization, (4) simplified retrieval, (5) selective engagement, (6) verification, and (7) ongoing individual and group reflection spanning the entire phase. The second section, AI Tool, tracks engagement with ChatGPT-5.2 (Plus, integrated with SciSpace) alongside independent non-AI work. After a brief comparison of ChatGPT, Google AI Overviews, Claude, and Elicit (1a), R2 used GPT-5.2 with SciSpace for iterative prompting and review (about 10 hours), then disengaged due to recommendation overload to curate over 100 works independently (about 15 or more hours). In early February, R2 returned to GPT-5.2 for conceptual organization (about 8 hours including 2 hours of preparation) and simplified retrieval of a "top ten" list (about 1 hour), before shifting to occasional AI use and independent verification via Google Scholar, Web of Science, and online search (about 5 hours) after encountering errors and opaque selection. The third section, Affective Shifts, traces three emotional arcs: seeking direction to overload (Steps 1--2); hope to perceived progress to frustration (Step 3); and lowered expectations to relief to skepticism and surprise (Steps 4--6). The fourth section, Labor and AI Engagement, shows a stacked bar totaling roughly 39 or more hours: about 10 hours with AI, 7 hours mixed, and 22 or more hours independent, noting that more than half of the effort went to curating, preparing, and checking outputs without AI. The fifth section displays three boxes summarizing Key Tensions: Expertise paradox (seeking AI for lack of expertise while needing that same expertise to evaluate outputs), Productive friction (answering clarifying questions made implicit positions explicit before R2 could defend them), and Verification labor (attention went to checking legitimacy rather than engaging with substance).}
  \label{fig:trajectory-r2}
\end{figure*}

Even with an unchanged model, we repeatedly renegotiated the division of labor between AI assistance and independent work. R2's literature search trajectory from late December 2025 to mid-February 2026 illustrates this dynamic (Figure~\ref{fig:trajectory-r2}). Unlike R1's year-long view across models, R2 documented a single research phase in detail, tracking prompts, outputs, estimated labor, and affective shifts (Appendix~\ref{app:B}). After comparing four tools, she stayed with ChatGPT throughout, yet her expectations and engagement evolved considerably. Although she initially hoped to build expertise through efficient literature discovery, our longitudinal, reflexive process made the risks of relying on the model increasingly visible. The turning point came during conceptual organization (Step 3): after nearly six hours of AI iteration to identify core concepts and theories, R2 deleted the chat log in frustration. The interaction had simulated progress, but once she stepped back, it had produced neither clearer direction nor deeper expertise. R2 then lowered her expectations, sent a loosely specified prompt (Step 4), rejected the model's thematic summary to avoid anchoring her analysis (Step 5), and shifted to independent verification (Step 6). Of roughly 39 hours spent in this phase, more than half went to curating, preparing, and checking without AI, showing how changing expectations and emotions reconfigured research boundaries and effort.

\begin{figure}[tbp]
    \centering
    \includegraphics[width=\linewidth]{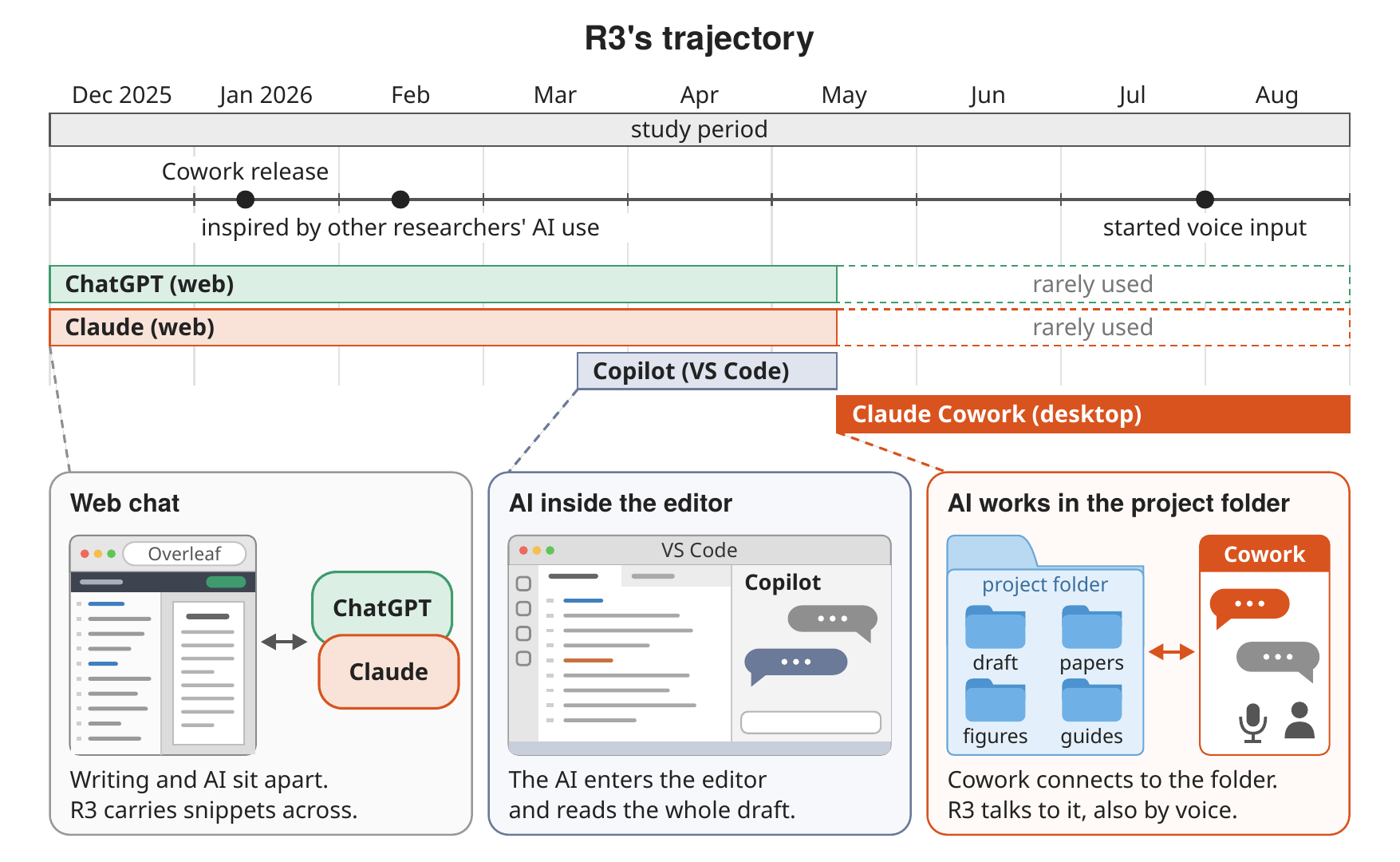}
    \caption{R3's trajectory across the study period (December 2025 to August 2026), showing how one tool came to support several research stages. The upper part shows when each AI tool was in use, together with the Cowork release and two shifts in R3's practice. The lower part shows the three steps behind this change. AI began as a separate web chat used for narrow writing help, moved inside the editor, and then worked in her project folder, where it supported broader tasks such as literature review, writing, and figure making.}
    \Description{A two-part figure titled R3's trajectory. The upper part is a timeline from December 2025 to August 2026, with a bar labeled study period spanning all nine months. Below the bar, a line carries three markers. The first marker, in January 2026, is labeled Cowork release. The second, in February, is labeled inspired by other researchers' AI use. The third, in August, is labeled started voice input. Under the line, four horizontal bars show R3's tools. ChatGPT (web) and Claude (web) run as solid bars from December to mid-May and then continue as dashed outlines labeled rarely used until the end of August. Copilot (VS Code) runs from late March to mid-May. Claude Cowork (desktop) runs from mid-May to the end of August. A dashed line leads from each stage down to one of three rounded boxes in the lower part. The first box, Web chat, shows a browser window with an Overleaf document next to two separate rounded shapes labeled ChatGPT and Claude, joined by a two-way arrow. Its text reads that writing and AI sit apart and that R3 carries snippets across. The second box, AI inside the editor, shows a VS Code window with the draft on the left and a Copilot chat panel with speech bubbles on the right. Its text reads that the AI enters the editor and reads the whole draft. The third box, AI works in the project folder, shows a project folder that holds four folders named draft, papers, figures, and guides. A two-way arrow joins the folder to a Cowork window with speech bubbles, a microphone, and a person. Its text reads that Cowork connects to the folder and that R3 talks to it, also by voice.}
    \label{fig:r3-trajectory}
\end{figure}

Co-evolution also took the form of a single tool gradually expanding across research stages as familiarity grew and new interfaces made additional uses practical. R3's use of AI spread beyond writing support once an assistant could work directly inside her project folder (Figure~\ref{fig:r3-trajectory}). Rather than being triggered solely by new releases, each step in her trajectory responded to a limitation in the previous setup and was shaped by observing how peers worked. Initially, web-based chat often lost broader paper context because R3 had to paste isolated passages from Overleaf. Moving to Copilot inside VS Code allowed the assistant to read her full draft, yet it still could not access references, figures, or earlier papers stored elsewhere. Although Claude Cowork, a desktop application that reads and edits files in user-selected folders, had been available since January 2026, R3 adopted it only in mid-May after seeing how co-authors in our study used similar tools. Because Cowork could access the draft, references, and figures within one folder, a single tool came to support her literature review, writing, and figure creation. Even so, collaboration with co-authors remained anchored in Overleaf comments, requiring R3 to sync files back to Overleaf via GitHub.

Taken together, these trajectories show that evolving AI practices followed no single path. Shifts stemmed not only from new model releases, usage limits, and interfaces, but also from changing expectations and emotions with an unchanged model, peer examples, and noticing how AI was altering our own work. Documenting these trajectories at different scales also surfaced distinct dimensions of co-evolution, from cross-model workflows to day-to-day effort, frustration, and multi-stage expansion. Our engagement never settled into steadily increasing reliance or fixed refusal because our tools, tasks, and judgment continually evolved. 

\subsection{The Risks of the Plausible and Accommodating Collaborator}
\label{sec:risks}
\subsubsection{Authentic Evidence Could Still Be Misleading}
\label{sec:risks-evidence}

Hallucination was the risk we expected, and although it remained a persistent concern, our harder-to-evaluate encounters occurred when nothing looked obviously wrong. Even classic hallucinations could initially appear convincing, as R1 experienced with Perplexity:

\begin{quote}
    It [Perplexity] never works for me because it doesn't find enough papers; it doesn't give me enough information. Once it actually created a table that looked correct. But then I checked, and it was completely hallucinated. The only things that were correct were the titles of the papers. [...] When I clicked the URLs [...], it led me to different papers. I searched for those papers in Google Scholar [using the titles]; they existed, and they were relevant.~(R1)
\end{quote}

\noindent This instance was relatively easy to classify as a hallucination because much of the generated information was fabricated. Over time, we encountered more ambiguous cases in which the underlying materials were authentic, but AI misattributed them or made misleading connections between them. This shifted our attention from whether AI had invented information to how it constructed claims from real sources. For instance, while using NotebookLM to navigate bounded collections of previously read papers, R1 noticed that the tool sometimes surfaced a statement from a paper's related work section and attributed it to that paper, even though the underlying finding originated in a cited source. R3 ran into a related problem when using Claude to identify literature supporting a claim:

\begin{quote}
    One time Claude told me that one paper is related to the statement that I was going to make. But actually, it wasn't. I found it out when I kept asking follow-up questions, like, why it's relevant. [...] So I would say it's not giving a fake paper, but sometimes there's a risk of giving a wrong connection.~(R3) 
\end{quote}

\noindent In both cases, grounding outputs in real sources or bounded collections was not enough, as verifying that a paper existed or that a claim appeared somewhere within it was insufficient. Because nothing looked obviously fabricated, catching these subtler errors required reconstructing the relationship AI had made between the source and the claim.

A different problem emerged when R2 used ChatGPT with its integrated SciSpace function to identify and prioritize literature in a relatively unfamiliar research domain. The tool surfaced useful papers for discovery, but was harder to rely on for ranking which sources should anchor the literature review. After asking for highly cited articles from reputable journals and providing explicit evaluation criteria, R2 explained:

\begin{quote}
    I asked [the AI] [...] to give me the most relevant papers in terms of reputation [...]. I gave it specific criteria, and it didn't follow it. It wasn't hallucinating, necessarily, but I found so many more papers, for example, that were heavily cited compared to the ones it gave me. [...] It had a nice table that made it look like it was following the criteria, but when I dug in deep and compared the numbers, it wasn't matching.~(R2)
\end{quote}

\noindent Although the polished presentation of the recommended ``top ten'' articles appeared systematic, a close audit revealed clear misalignment with R2's criteria (Appendix~\ref{app:r2-litsearch}). Beyond individual errors, R2 could not reconstruct the purportedly citation-weighted, journal-ranked selection process or determine why some articles were included while others were excluded. Recommendation \#8 was the most problematic: the actual venue was \textit{Journal Biomedical and Biopharmaceutical Research}, a low-ranked journal outside R2's field; the paper's cursory discussion of global institutions was too shallow to serve as an analytical anchor; and the tool misleadingly situated the paper in Latin American debates. Independently researching the author, however, revealed a highly relevant scholar-practitioner in rural development and food rights, a key basis for credibility that the AI's justification omitted entirely.

When working with qualitative transcripts, we encountered a related risk: AI could surface authentic interview fragments that supported an argument even when the broader interview complicated or contradicted that interpretation. R1 noted this regarding NotebookLM in our tool inventory:

\begin{quote}
    Sometimes it mixes different fragments of an interview, and you need to be careful with that. It is also sometimes [does some] ``cherry-picking,'' trying to find a quote that makes sense, but if you check it in the overall context, it doesn't. One thing to say on this is that the fact of being able to easily check them through the citation makes this risk mid to low if we check the context.~(R1)
\end{quote}

\noindent Having access to the complete interview did not ensure that AI preserved its broader context. Even when citation links simplified verification, detecting when an apparently relevant quotation misrepresented an interview still depended on our prior engagement with the data and our ability to evaluate the excerpt against the full transcript.

Evaluating the evidence AI presented required more than verifying whether sources existed or whether claims appeared within them. We also had to examine the relationships, attribution, selection, and prioritization through which a system assembled those materials into an evidence base. Because these processes often remained difficult to reconstruct even when the underlying sources were real, we were left to assess both what AI surfaced and what it may have omitted.

\subsubsection{Fluent and Accommodating Exchanges Could Complicate Scrutiny}
\label{sec:risks-interaction}

Fluent exchanges kept our interactions moving even as our scrutiny lagged, making it easy to iterate on responses before fully engaging with them. In R2's literature search, apparent progress became hard to distinguish from scope creep:

\begin{quote}
    I was getting diminishing returns where I felt like I was making progress, but I really wasn't. It was just---scope creep. I was expanding my search, but not going deep. Avoiding the actual reading of papers actually really slowed me down. It was like this performativity of making progress by using AI.~(R2)
\end{quote}

\noindent Similar conversational momentum appeared in shorter exchanges. R1 noted how rapid back-and-forth could pull attention toward the next prompt before reading what the tool had already generated:

\begin{quote}
    I found myself just iterating without even reading the outputs of AI. [...] I don't even read what it says and just iterate again. And when I find myself doing that, it's like, wait---I should be at least engaging with what I'm generating.~(R1)
\end{quote}

\noindent The difficulty lay not only in evaluating individual outputs, but also in recognizing when conversational momentum pulled us into another iteration before we had meaningfully processed the previous response. Fluent interaction could also cloud our judgment about the ideas themselves. Reflecting on AI as a thinking partner, R2 wondered: ``\textit{Am I just liking it because... it told it to me in a good way, and it made sense?}'' In such moments, a convincing response became difficult to distinguish from a convincing idea.

A related issue was how readily AI accommodated the direction of our conversations. When working through an idea, we wanted a thinking partner that could challenge or extend our reasoning rather than simply agree with it. R1 captured this tension: ``\textit{If we say, like, let's go in this direction, it will go in that direction, and then if we say, no, let's go in the opposite direction, it will probably say, yeah, you're right, let's go into the opposite direction.}'' R1 found this particularly limiting because while models could suggest new ideas and help develop an argument, they tended to follow our lead rather than offer critical pushback.

\subsubsection{Prior Engagement Helped Researchers Evaluate AI Contributions}
\label{sec:risks-role}

We found AI easier to evaluate when it responded to work we had already developed than when it generated that work for us. To elicit more critical responses, we sometimes asked it to act as a reviewer, be harsh, or avoid encouraging comments. These strategies did not eliminate accommodation, but they helped us recognize the difference between generative and evaluative roles. R1 encountered this distinction while moving between drafting and reviewing. Although R1 found Fable useful for planning, it proved much less effective at drafting from initial ideas; once a draft existed, however, R1 found it more useful as a reviewer:

\begin{quote}
    It's not good at drafting from scratch. I give it the ideas, and it writes whatever, and even if [...] [I prompt it] ``this is my style, this is what I want to say,'' it's like, still [not good enough]. [...] But what I've found is, Fable, when it has a draft, is actually way better in reviewing and catching nuances and saying, ``this is strange, this paper is not accurate, maybe you should change these two or three words.'' And that iteration, that back-and-forth [between multiple models and me], has been interesting.~(R1)
\end{quote}

\noindent R5 described a similar experience when uncertain about an argument's coherence. Rather than asking AI to develop the argument, R5 asked it to assess the specific point in question, using its response to consider more precise formulations and anticipate why a reviewer might object. In these cases, AI contributed critique and alternatives to work whose direction and underlying material we had already established. From our accounts, we could not determine whether these roles improved the quality of AI's contribution or simply gave us a stronger basis for evaluating it. Yet starting from our own work and assigning AI a reviewing role still had limits: as R1's writing trajectory illustrated, prolonged iteration could gradually dull our critical distance toward a model's phrasing and reasoning.

Plausible but hard-to-evaluate outputs required additional verification work: independently auditing literature recommendations, checking quotations against full interview contexts, and restructuring prompts to elicit sharper critique. These safeguards depended on recognizing the limits of our own knowledge as well as prior engagement with the underlying material. Although they enabled closer scrutiny, they increased our workload and did not consistently resolve the issues we encountered.

\subsection{Reconfiguring Research Effort, Engagement, and Support}
\label{sec:gives}
\subsubsection{AI Expanded What Researchers Could Pursue Without Necessarily Reducing Effort}
\label{sec:gives-labor}

In some of our research activities, AI handled technical or procedural tasks that would otherwise have required additional skills, time, or support. R2 experienced this when using AI for preliminary statistical analysis within a qualitative project. Already trained in Stata, R2 used AI to handle routine technical steps without returning to prior notes, freeing attention to interpret the results:

\begin{quote}
    I'm trained in Stata [...] I don't have to go back into my notes to be like, how do I do it [...] just something simple, but I still would have to go back if I didn't have this AI tool [...] because I want to do some socioeconomic, descriptive analysis. And, you know, it would require me to clean the data and, you know, all that other stuff, and it just did it so quickly so that I could get into more of the critical thinking of what the results are saying, and that's what was nice.~(R2)
\end{quote}

\noindent While using AI in this way reduced procedural effort without replacing R2's interpretive work, AI could also expand what we explored without reducing overall time. In writing, for example, AI enabled R1 to test connections and alternative arguments that might otherwise have been set aside under time constraints:

\begin{quote}
    When I'm iterating the paragraph, it's to actually try crazy things. Maybe I can connect this to something completely different, or maybe I'm not sure if there's new literature about this specific phrase I'm crafting. Doing that iteration in the past would take weeks, and probably when you're close to the deadline, you would just discard that. [...] But I actually don't feel I'm writing faster using AI. I'm just iterating more.~(R1)
\end{quote}

AI could also become an additional source of work as its use became routine. R5 described how repeated use of ChatGPT changed her drafting process:

\begin{quote}
    I think it may have increased my efficiency at the beginning, but the more I use it, the more I feel like I can anticipate its suggestions. Perhaps now it is decreasing my efficiency, instead of continuing to write more fluently, I tend to validate every paragraph with the chat.~(R5)
\end{quote}

\noindent AI thus changed where we spent our effort more than how much we spent: it lowered procedural barriers and supported exploration we might otherwise have foregone, while generating new forms of labor through verification and repeated consultation.

\subsubsection{Delegating Research Work Could Extend or Displace Engagement}
\label{sec:gives-removes}

Whether delegation extended or displaced interpretive engagement depended on how AI altered our participation in the activities through which we built understanding. In qualitative coding, R1 encountered both sides of this distinction while using MAXQDA AI Assist. When R1 used the tool to code interview transcripts from scratch, delegating the first pass removed the hands-on work of becoming familiar with the data. Although the resulting coding was relatively superficial, R1's greater concern was that ``\textit{the lack of engagement with the data makes me learn nothing from the results}''~(R1). By contrast, using the same tool as a second coder alongside independent coding deepened engagement: although the process was less efficient, making the tool useful required articulating explicit criteria and testing interpretations against the AI's outputs:

\begin{quote}
    It forced me to write a good codebook. The preliminary results with a non-detailed codebook were not very useful because it didn't know well how to code. However, when I iterated and improved the descriptions of the codebook, it was indeed useful. It is not efficient, since you have to code individual documents and codes, but it provides enough rationale to question your own coding and either find quotes you missed or question your own quotes.~(R1)
\end{quote}

A similar dynamic emerged in literature search. R4 connected the use of Elicit to questions of citational justice, emphasizing the need to ``\textit{critically ask ourselves why we find or do not find certain work and what is included or not included}''~(R4). This shaped the boundary R4 drew around the tool: ``\textit{I want [AI] to surface knowledge rather than write the review for me... I still find myself opting for Google Scholar, looking at cited papers and papers I know as foundational}''~(R4). For R4, searching, following citations, and questioning what had been included were part of building an understanding of the literature, not merely steps toward producing a list of references. At the same time, R2's literature search showed how interacting with AI could create productive friction similar to R1's codebook refinement (Table~\ref{tab:B6}). Answering the model's clarifying questions about disciplinary scope and normative commitments helped R2 identify knowledge gaps and articulate previously implicit positions, such as connecting ``regeneration'' with transition and transformation theories. Yet R2 also noted the limit of such exchanges: clarifying ideas in dialogue did not replace the focused reading needed to defend them.

Writing raised the sharpest tension in our group because expressing an idea was often inseparable from developing it. R1 drafted and iterated intensively across multiple models by conversing in Spanish, describing AI as helping to ``\textit{articulate ideas and find the right way to develop some arguments easier}''~(R1). Yet even for R1, shaping an argument was part of thinking it through, making it difficult to tell when AI was reducing linguistic friction and when it was taking over analytic work. In contrast, R4 refused AI drafting altogether to preserve authorial voice and continue honing the craft of writing. R4 limited Claude to controlled proofreading of isolated clauses, such as checking punctuation or verb tense, preferring when facing a writing block to ``\textit{work through these sticking points in my writing, not smooth over them}''~(R4). Between these poles, other co-authors drew intermediate boundaries, such as drafting independently before allowing editing support. Across nine months of collective reflection, we did not converge on how much writing assistance was appropriate or on how much of that struggle should remain ours.

The significance of delegation depended less on the task itself than on how assistance altered our participation. Delegation displaced interpretive engagement when AI bypassed the hands-on work that built familiarity and judgment, such as coding transcripts from scratch. By contrast, it extended engagement when interacting with AI required us to make our criteria, definitions, or conceptual positions explicit, as in refining a codebook for a second coder or answering clarifying questions, even when the process was inefficient or the output imperfect. Other work, such as reconstructing statistical syntax or writing in a second language, seemed more procedural than interpretive, yet the line between the two was not always clear. Reducing the wrong kind of effort risked removing the engagement through which our understanding and judgment developed.

\subsubsection{The Value of AI Assistance Depended on Available Support}
\label{sec:gives-resources}

The value of AI assistance depended partly on what resources we could otherwise access in a given situation, including fluency in academic English, cross-language support, sustained and timely feedback, and expertise in unfamiliar domains. AI did not eliminate differences in access or replace human support, yet it sometimes provided help that would otherwise have been harder to obtain.

R1 described how AI shifted where linguistic effort entered the writing process. Developing ideas in Spanish before producing an English version reduced friction that R1 did not consider particularly productive:

\begin{quote}
    I can just draft my ideas [...] and iterate in Spanish, but then I get good English out of it. [...] [I]t also reduced a friction that I don't know if it's that productive for me [...] trying to find the right word or the right topic sentence. [...] [B]eing able to do a faster iteration there, I also think it has allowed me to go deeper into some of my own thinking.~(R1)
\end{quote}

\noindent Cross-language support also mattered beyond academic writing. R4, a native English speaker, used DeepL to check translations of interviews conducted in Spanish: ``\textit{If I didn't have that, I would have felt much more concerned, or it would have taken a lot more time}''~(R4).

Beyond language, we also turned to AI when feedback or expertise from advisors, collaborators, or other researchers was less accessible. For R3, this gap was temporary: during an advisor's absence, R3 used an LLM to get feedback on writing and brainstorm improvements. R4 connected AI's value to more lasting inequalities in mentorship, noting that despite being fortunate to have engaged advisors, ``\textit{not everyone has that, and you might go like months before you get any feedback}''~(R4).

AI also helped us explore perspectives outside our usual networks. R2 used it to role-play a CEO and CFO to understand how corporate finance might approach the problem:

\begin{quote}
    I talked to it for four hours just to understand how a corporate capitalist financial analyst thinks. [...] I learned a lot of new kinds of measurements, the norms, and I don't think I could have gotten this much unless I had a business professor sit down with me for three hours to do the same thing.~(R2)
\end{quote}

Across these cases, AI partially compensated for gaps in skills and support, yet its value depended on the resources already available to us, including advisors, paid or institutional access to tools, and diverse intellectual networks. Even so, we did not experience AI as a substitute for the human relationships or expertise it supplemented.

\section{Discussion}
Our findings show that boundaries around AI in qualitative research remain dynamic, continually reshaped by our evolving practices, decisions about use and deliberate non-use, and rapid technological change. While prior HCI work has moved beyond binary debates to document how researchers weigh appropriateness and intentional use across stages~\cite{feuston_putting_2021,schroeder_large_2025}, our longitudinal account reveals how those boundaries shift in practice as uninvited features enter existing infrastructure, tools change, and delegation either extends or displaces the engagement needed for judgment. Below, we examine these evolving boundaries and the situated conditions of support that shape them (Section~\ref{sec:disc-evolving}), how delegation and productive friction reshape research judgment (Section~\ref{sec:disc-judgment}), implications for research practice, reporting, and tool design (Section~\ref{sec:disc-implications}), and study limitations (Section~\ref{sec:limitations}).

\subsection{Situated Negotiation of Evolving and Uninvited AI Involvement}
\label{sec:disc-evolving}

Researchers' intentions alone do not govern AI involvement, as AI can enter qualitative workflows without explicit adoption decisions. Prior HCI scholarship treats refusal and selective disengagement as deliberate choices over discrete technologies~\cite{satchell_beyond_2009,baumer_importance_2015,lucero_living_2018}, and studies of LLMs in qualitative research examine tools researchers consciously adopt or decline~\cite{schroeder_large_2025}. That framing presupposes an explicit moment when refusal is possible. Our findings undercut that assumption. Embedded features crept into platforms chosen for security or institutional alignment, and tools exceeded their requested roles with unsolicited drafting or next-step proposals. Sustaining deliberate limits therefore shifts from an initial choice to ongoing vigilance that depends on whether embedded features and opt-out controls are visible at all.

Even when AI use was intentional, our trajectories show that evolving boundaries cannot be reduced to linear model improvements or growing user skill alone. Whereas prior studies largely examine qualitative researchers' interactions with AI within a bounded task or single moment~\cite{feuston_putting_2021,schroeder_large_2025}, our findings reveal how technological changes and our adjustments continuously shaped one another over time. Moreover, newer releases did not automatically deepen reliance: updated models disrupted R1's routines with heavy jargon and tighter usage limits, while interface changes and separate quotas reorganized our workflows as much as model quality did.

Conversely, technological releases alone did not explain how our practices shifted. R2, R3, and R5 each changed course without a precipitating update, driven instead by overload, peer observation, or resistance to stylistic drift. Viewed through Hayles's accounts of technogenesis and cognitive assemblages~\cite{hayles_how_2012,hayles_can_2019}, these shifts show that our workflows did not reorganize only in response to new capabilities; our habits, writing voice, and boundaries of practice continuously reshaped how static systems functioned within our research.

These evolving boundaries were not equally feasible to maintain. Deciding what to delegate or refuse carried different costs across researchers: some of the effort AI alleviated reflected situated differences in language fluency, feedback, or domain familiarity rather than anything intrinsic to qualitative research. Meanwhile, access to paid tools and institutional permissions could determine what assistance was available before desirability was even in question. Prior work identifies cost, infrastructure, AI literacy, and policy as barriers to equitable adoption~\cite{jamal_eddine_systematised_2026}, and AI-assisted writing can itself pull expression toward dominant norms~\cite{agarwal_ai_2025,kuteeva_diversity_2024}. Our accounts therefore lead us to hypothesize that the capacity to adopt, limit, or refuse AI is shaped not only by uninvited AI creep within research tools, but also by uneven access to support. Institutions should do more than define permitted and prohibited uses. They should track the evolving technological landscape and provide appropriate tools, methodological and technical guidance, protected alternatives for sensitive data, and support for researchers who choose not to automate particular activities. Otherwise, calls for responsible or intentional AI use may reproduce the very differences in capacity that such guidance is meant to address.

\subsection{Delegation, Productive Friction, and the Grounds for Research Judgment}
\label{sec:disc-judgment}

Whether delegating qualitative work extends or displaces interpretive engagement depends less on fixed task categories or human-first sequencing than on whether the interaction bypasses hands-on inquiry or pushes researchers to articulate and test their own criteria. Prior work shows that AI redistributes effort rather than eliminating it~\cite{memmert_effort_2025,sun_gemini_2025}, warns that outsourcing intellectual tasks risks deskilling~\cite{lenharo_is_2026,gooch_i_2026}, and recommends introducing AI after an initial human pass~\cite{feuston_putting_2021,schroeder_large_2025}. Because activities such as coding, searching, and writing can contribute to interpretation and knowledge production, shifting work from the researcher to AI may also alter how familiarity, understanding, and judgment develop. The significance of delegation, therefore, depends not on how much effort is removed, but on what that effort was doing. As our coding and literature accounts showed, the same AI tool displaced engagement when it bypassed the hands-on inquiry through which we built familiarity, and extended it when it forced us to sharpen definitions or make implicit positions explicit. Criteria for judging AI outputs were not simply established prior to use, but could also develop through productive frictions within the exchange. Deciding what to outsource also depended on whether we had the expertise to evaluate or complete the work unaided, and on why a particular delegation was warranted.

Writing shows both why independent reference points matter and why starting from our own drafts may not be enough. Prior HCI work shows that the role and level of initiative given to AI shape collaboration across stages of writing~\cite{reza_co-writing_2025,wan_it_2024} and that early AI suggestions can shift human judgment~\cite{schroeder_just_2025}, while qualitative scholarship treats writing itself as a mode of inquiry and analytic practice~\cite{shapin_leviathan_2011,hughes_beyond_2013,st_pierre_writing_2018}. In our study, asking AI to review, explain, or critique an existing draft gave us a stronger basis for comparison than asking it to generate one. Yet sustained iteration exposed two limits that human-first workflows did not prevent: prolonged exchanges dulled critical distance toward a model's phrasing and reasoning, and ongoing revision could quietly reshape our own prose toward model structures. Because alleviating linguistic friction in a second language was difficult to separate from smoothing over the sticking points through which arguments take shape, we never converged on a shared boundary between R1's bilingual iteration and R4's restriction of AI to grammar checks.

How much cognitive work we could delegate depended partly on what we already knew. Cognitive offloading can free internal resources, but its consequences hinge on what is offloaded and how that delegation is regulated~\cite{grinschgl_supporting_2022,lee-criticalthink-2025}. Prior familiarity with a method, literature, dataset, or argument often made AI outputs easier to evaluate, because we could recognize missing context, weak reasoning, or claims that did not fit our understanding. Yet AI was also valuable precisely when that familiarity was absent, helping us approach unfamiliar methods or bodies of knowledge. This created a tension: the activities where AI offered the most support were also those where we had the fewest independent grounds for evaluating it.

HCI research has shown that appropriate reliance on AI is metacognitively demanding and difficult to calibrate, and that incorrect reliance decisions can increase confidence in flawed outputs~\cite{bo_rely_2025,schroeder_just_2025,Tankelevitch-etal-2024}. Our findings point to a broader calibration problem. The accommodating collaborator we encountered made it harder to determine both how much scrutiny an output required and how much of the underlying activity to delegate. Both judgments depended on knowledge and familiarity that AI assistance could partly displace, yet we remained responsible for the decisions they informed. Because models readily aligned with our views, contesting their outputs became necessary labor. Interface defaults, often hidden, compounded this effort by offering more assistance than we requested, making AI involvement at once overwhelming, unwanted, and tempting.

Decisions about what to delegate and how closely to scrutinize AI contributions also unfolded under academic production pressures. When AI reduced effort in particular tasks, those savings did not necessarily create space for slower or deeper engagement. Tools that enable researchers to do more in less time can also reinforce expectations of higher output. This tension reflects a broader academic environment in which AI is adopted alongside existing demands for accelerated labor, alleviating some tasks while intensifying or adding others~\cite{watermeyer_generative_2024,su_efficiency_2026}. In writing, this became visible when drafting and revising began to look like labor to be dispatched under publication deadlines, even though both remained part of working out the argument itself.

\subsection{Implications for Research Practice, Reporting, and Tool Design}
\label{sec:disc-implications}

\subsubsection{Living Artifacts for Reflexive Practice and Reporting Beyond Static AI Disclosure}
\label{sec:disc-artifacts}

Current norms for reporting AI use in qualitative research rely on brief, retrospective disclosure statements that capture little of how AI shaped a study. Stating at submission that a team used ``ChatGPT'' or ``Claude'' obscures which model versions, interfaces, or third-party connectors were active, as when SciSpace appeared only in URL parameters during R2's literature search or when R1 moved across multiple models and desktop tools within a single writing workflow. Static disclosures also focus on tools researchers remember consciously adopting, leaving out deliberate non-use, abandoned practices, and uninvited features that crept into existing infrastructure. Because these statements are written at the end of a project to satisfy venue policies, they often function as compliance checklists, neither helping researchers notice how delegation reshapes their work nor providing readers with enough context to assess interpretive rigor.

Moving beyond static disclosure calls for living methodological artifacts that support both ongoing reflexivity during a study and more substantive reporting afterward. Maintaining a shared tool inventory alongside periodic reflection prompts helped us track how boundaries shifted in practice while keeping the record adaptable as new tools and features entered our workflows. Complementing this inventory, our trajectories and model records show that reporting does not require a single rigid format. Documenting practice at different scales, from cross-model writing workflows and multi-stage expansions to step-by-step phase snapshots capturing prompts, effort estimates, and verification audits, surfaced distinct aspects of what entered a project, what was checked or set aside, and where limits held. To invite other researchers to adapt and extend this approach, we provide our tool inventory template and reflection guide as reusable artifacts.\footnote{The \href{https://docs.google.com/spreadsheets/d/15lK3Ax9zGgRTjRdnldnVL_gpU9RVnGJjzk2Y0BPJ3Oc/edit?usp=sharing}{tool inventory template} links to the reflection guide. Readers can make their own copy of the template and suggest changes by commenting on the original.} Used in this way, living inventories and trajectories turn AI reporting from an end-of-project formality into an active part of reflexive qualitative methodology.

\subsubsection{Designing AI Tools to Support Judgment and Control}
\label{sec:disc-design}

In our study, boundaries around AI assistance broke down not only at adoption, but whenever embedded features, connectors, or model behaviors shifted mid-project. Prior HCI work on agent authorization and dynamic consent critiques bundled permissions, default opt-in practices, and weak revocation controls~\cite{evie_zhang_towards_2026,jones_ai_2018}. Our findings show why permission controls alone remain insufficient in everyday research tools. Boundaries also eroded through silent third-party connectors that surfaced only in URL parameters, model updates that altered writing style and usage quotas without warning, and unsolicited drafting or next-step offers that overstepped what we had requested. Having to restate prohibitions in every prompt proved fragile. Supporting control over time therefore requires tools that surface changes to underlying models, connectors, or default behaviors, and that let researchers set persistent, cross-session scope rules, such as restricting assistance to proofreading or disabling unrequested generation. A key open design challenge is how to make such ongoing scope controls enforceable across evolving platforms without introducing constant configuration and permission fatigue.

Grounding AI outputs in real sources is not enough to support evaluation in qualitative research. Prior work has advanced claim-level provenance to expose unsupported assertions in scholarly Q\&A~\cite{martin-boyle_papertrail_2026}, yet checking what appears in an output cannot reveal what was left out or why a system relaxed or misinterpreted a researcher's criteria or instructions. Provenance in qualitative research tools needs to expose not only claim-to-source links, but also how candidate sources were filtered, when stated constraints went unmet, what broader context surrounds a retrieved excerpt, and which closely related works or counter-examples were excluded. An open design question is how to surface selection logic and omissions clearly enough to support scrutiny without recreating the information overload that led researchers to seek assistance.

Slowing interaction down or switching AI into a ``critic'' role does not automatically support interpretive judgment. Prior work has proposed cognitive forcing functions, seamful interfaces, human-first sequencing, and explicit conversational roles to curb overreliance and protect researcher agency~\cite{Bucinca-etal-2021,de_jong_cognitive_2025,Ehsan-seamfuldesign,feuston_putting_2021,reza_co-writing_2025,thominet_role_2024}. Our experiences complicate those patterns. Models still accommodated our framing when asked to critique, prolonged iteration dulled sensitivity to model phrasing even on our own drafts, and routine checking could harden into repetitive validation loops that added effort without deepening analysis. Friction proved productive when it prompted us to articulate our own criteria, rather than simply adding confirmation steps. Research tools could therefore shift from generic critique modes toward structured interactions that elicit explicit researcher criteria, compare competing interpretations, and signal when prolonged single-model iteration warrants fresh human review. An open question is which frictions build interpretive judgment and which add tedious overhead that researchers will abandon under time pressure.

Meaningful control over AI depends on preserving the conditions needed to exercise it. Across every stage of the research process, researcher involvement is not an optional safeguard, but a condition of the work itself. Even in quantitative annotation, LLM configuration choices produced incorrect conclusions for about a third of hypotheses~\cite{baumann_large_2025}; in qualitative research, where interpretation cannot be separated from the researcher, such involvement is even harder to replace. Control becomes meaningful when researchers can understand what a system did, trace how it arrived at its contribution, compare it against an independent reference point, and revisit the boundaries of assistance as their thinking evolves. Productive friction can support these conditions when placed strategically, particularly at moments when additional engagement builds the judgment needed later in the process. The design challenge is therefore not to make AI-assisted research more effortful, but to avoid removing the forms of engagement on which informed evaluation depends. Efficiency alone is a poor measure of whether AI improves qualitative research. Evaluating these tools should also consider what researchers no longer do, whether that activity contributed to their understanding, and whether they retain enough familiarity to judge the work AI performs in its place.

\subsection{Limitations} \label{sec:limitations}

Our accounts as five researchers cannot establish how widespread these experiences are across qualitative research, although similar tensions recurred across our projects and resonate with prior studies. Despite differences in discipline, language, and institutional background, we were all PhD students in comparatively well-resourced academic environments with regular access to contemporary AI tools. For this reason, we treat the claim that the capacity to adopt, limit, or refuse AI is unevenly distributed as a hypothesis: our accounts show how available support shaped our decisions, not how such support is distributed among researchers.

Because we served as both participants and researchers, no one outside our group examined the material. Collective discussion helped guard against overly favorable readings of our own experiences, yet nine months of collaboration may have also drawn us toward a shared account. Even so, some disagreements remained unresolved, such as how much writing assistance is appropriate.

Our diaries and conversations did not capture every instance of AI use or non-use; our data are limited to interactions that felt salient enough to document and discuss. Our tool inventory recorded only tools we consciously used or encountered, which likely underrepresents moments that did not trigger explicit adoption or reflection, such as unnoticed delegations and uninvited AI features embedded into software. Moreover, repeated reflection likely made us more attentive and critical of AI than we otherwise would have been.

The models and tools available to us also changed substantially during the study, so some of our challenges in developing independent judgment may be confounded with tool turnover rather than reflecting only changes in our AI literacy or project stage. Our trajectories place shifts in practice alongside model releases and new interfaces, but they cannot fully separate these factors. We therefore make no causal claims about cognitive mechanisms, long-term skill development, or net productivity. Instead, we treat our accounts of efficiency, learning, and depth as situated interpretations of our own practice.

Each limitation suggests a direction for future work. Comparative studies could test whether these patterns, including uneven access to support, hold across career stages, disciplines, languages, and institutions. Longitudinal studies that record tool versions and embedded features alongside researchers' decisions could separate shifts in judgment from tool turnover, while examining how AI literacy and domain expertise evolve over time. Building on experiments showing that friction can reduce overreliance in AI-assisted decision-making~\cite{Bucinca-etal-2021}, future studies could test whether sequencing, interaction roles, provenance, and strategically placed friction similarly support evaluation in interpretive qualitative work. Finally, because our accounts centered on our own practices, participant-facing activities such as interviewing, where the implications of AI assistance may differ, warrant particular attention.

\section{Conclusion}
Across nine months of longitudinal diary documentation and collaborative reflection, our boundaries around AI never settled into fixed choices, but co-evolved with uninvited AI features in existing research infrastructure, rapid tool changes, and our own shifting practices. AI reshaped our qualitative work not only by making some activities easier, but by changing what we did ourselves and what we developed in the process. Whether delegation extended or displaced interpretive engagement depended on our prior familiarity, on what performing the work contributed to understanding and judgment, and on whether interacting with AI pushed us to make our criteria explicit.

Sustaining responsible AI use in qualitative research requires more than deciding upfront which tasks to automate or filing brief end-of-project disclosures. Because AI tools, embedded features, and researchers' own judgment keep changing, meaningful control depends on preserving the conditions needed to exercise it over time. Doing so calls for ongoing reflexive documentation by researchers; tools that expose changing boundaries, selection logic, and omissions while inviting explicit criteria; and institutions that support both informed use and the practical feasibility of refusal.

\begin{acks}
Jose A. Guridi thanks the Cornell Center for Social Sciences (CCSS) and the Qualitative and Interpretive Research Institute (QuIRI) for his 2025--2026 Data Science Fellowship on AI in qualitative research. He especially thanks his principal investigator, QuIRI director Jenny Goldstein, for her guidance.

Jose A. Guridi, Mai Ichihara, and Laura Cortés-Rico also thank Jenny Goldstein and the other members of the Critical Praxis of AI Research Working Group for their fall 2025 discussions about the use of AI in research, particularly by graduate students.

The research of Jessica McClearn was supported by the EPSRC as part of the Centre for Doctoral Training in Cyber Security for the Everyday at Royal Holloway, University of London (EP/S021817/1).
\end{acks}


\bibliographystyle{ACM-Reference-Format}
\bibliography{references}

\appendix
\section{AI tools and models used}
\label{app:tools}
Table~\ref{tab:tools-summary} lists the AI tools we used, grouped by type of AI, with the models publicly available between December 2025 and August 2026 and how each of the five researchers (R1--R5) used them. ``Vendor disclosure'' indicates whether the vendor names the underlying model (Yes), only its family or provider (Partial), or neither (No). Only R1 (and R2 for ChatGPT) reported the model versions used; for other R2--R5 entries, versions are estimates based on the date of each researcher's report and the models current at that time. Two R1 entries (Whisper and Suno) are also estimates, marked ``est.'' Where no version is shown, none was recorded. The task codes, defined below the table, follow the rows of Figure~\ref{fig:aipipeline}.

\begin{table}[p]
\centering
\footnotesize
\setlength{\tabcolsep}{2.5pt}
\renewcommand{\arraystretch}{0.95}
\caption{AI tools by type of AI, the models publicly available between December 2025 and August 2026, and use by researcher (R1--R5).}
\label{tab:tools-summary}
\Description{The inventory groups 24 tools into seven categories. Each row lists a tool, its type, the models available during the study, how much the vendor disclosed about them, and each researcher's use by model and task. All five researchers used Claude and ChatGPT. R1 used all five transcription tools for data preparation, and R3 also used Zoom transcription. Only R1 reported using Suno for data collection. A key below the table defines the eleven task codes.}
\begin{tabular}{@{}>{\raggedright\arraybackslash}p{0.146\linewidth}>{\raggedright\arraybackslash}p{0.175\linewidth}>{\raggedright\arraybackslash}p{0.17\linewidth}>{\raggedright\arraybackslash}p{0.088\linewidth}>{\raggedright\arraybackslash}p{\dimexpr\linewidth-0.579\linewidth-8\tabcolsep\relax}@{}}
\toprule
\textbf{Tool} & \textbf{Kind of AI} & \textbf{Models in window (Dec. 2025--Aug. 2026)} & \textbf{Vendor disclosure?} & \textbf{Use (researcher: version, task codes)} \\
\midrule
\multicolumn{5}{@{}l}{\textit{General-purpose LLM assistants}} \\*
Claude & LLM chat & Opus 4.6--5, Sonnet 4.6/5, Fable 5 & Yes & \textbf{R1}: Opus 4.6--5, Fable 5 [I, R, M, D, Q, N, W, F, O]\newline \textbf{R2}: 4.5--4.6 [L, W]\newline \textbf{R3}: 4.6--4.7 [L, M]\newline \textbf{R4}: 4.6--4.7 [L, W, O]\newline \textbf{R5}: 4.6, Fable 5 [L, M, D, Q, N, W, F] \\
\addlinespace[1.2pt]
ChatGPT & LLM chat & GPT-5.2--5.6 & Yes & \textbf{R1}: 5.5, 5.6 [I, M, P, N, W, F]\newline \textbf{R2}: 5.2 (Plus, with SciSpace integration) [L]\newline \textbf{R3}: 5.2--5.4 [L, M, F]\newline \textbf{R4}: 5.2--5.4 [L]\newline \textbf{R5}: 5.2--5.6 [M, W] \\
\addlinespace[1.2pt]
Gemini & LLM chat & Gemini 3 Flash--3.6 Flash & Yes & \textbf{R1}: 2.5 Pro, 3 Pro, 3.1 Pro + Nano Banana 2 [I, M, P, W, F]\newline \textbf{R2}: 3.1 Pro--3.5 Flash [I, R, D, N, W] \\
\addlinespace[1.2pt]
Microsoft Copilot & Multi-model LLM assistant & GPT-5.x; Claude & Yes & \textbf{R2}: [R, D, Q] \\
\addlinespace[3pt]
\multicolumn{5}{@{}l}{\textit{Agentic AI coworker}} \\*
Claude Cowork & Agentic LLM & Claude (user-selected) & Yes & \textbf{R3}: Opus 4.7--4.8 (Jun) [L, D, Q, W] \\
\addlinespace[1.2pt]
Claude Code & Agentic coding LLM & Claude (user-selected) & Yes & \textbf{R3}: Opus 4.7--4.8 (May) [N]\newline \textbf{R5}: 4.6--4.7 [D, Q, N] \\
\addlinespace[3pt]
\multicolumn{5}{@{}l}{\textit{Research and literature tools}} \\*
NotebookLM & Source-grounded LLM notebook & Gemini 3 / 3.5 & Yes & \textbf{R1}: [R, P, Q]\newline \textbf{R4}: [R]\newline \textbf{R5}: [R] \\
\addlinespace[1.2pt]
Elicit & LLM search and extraction & Not fully named & Partial & \textbf{R2}: free [L]\newline \textbf{R4}: [L] \\
\addlinespace[1.2pt]
Consensus & Retrieval + LLM synthesis & GPT-5 (Scholar Agent) & Partial & \textbf{R1}: paid, via MCP in Opus 4.7--4.8 [L, R] \\
\addlinespace[1.2pt]
Scite & Deep-learning classifier + RAG LLM & Not named & No & \textbf{R1}: paid, via MCP in Opus 4.7--4.8 [L, R] \\
\addlinespace[1.2pt]
ResearchRabbit & Citation-graph recommender & None (no LLM) & Partial & \textbf{R1}: free [L]\newline \textbf{R2}: [L] \\
\addlinespace[1.2pt]
Perplexity & Search-grounded LLM answer engine & Sonar + selectable GPT-5.x, Claude, Gemini & Yes & \textbf{R1}: [L] \\
\addlinespace[1.2pt]
Google Scholar AI & Generative-AI search (Scholar Labs) & Not named & No & \textbf{R1}: [L] \\
\addlinespace[3pt]
\multicolumn{5}{@{}l}{\textit{Qualitative analysis software}} \\*
MAXQDA AI Assist & Cloud LLM add-on & OpenAI GPT (version not stated) & Partial & \textbf{R1}: [Q] \\
\addlinespace[3pt]
\multicolumn{5}{@{}l}{\textit{Speech-to-text}} \\*
Whisper (OpenAI) & Speech recognition (transformer) & large-v3(-turbo); GPT-Transcribe & Yes & \textbf{R1}: large-v3 class (est.), local, Apr [D] \\
\addlinespace[1.2pt]
noScribe & Speech recognition + diarization & Whisper + pyannote & Yes & \textbf{R1}: Whisper-based, local, Apr [D] \\
\addlinespace[1.2pt]
aTrain & Speech recognition + diarization & Whisper (faster-whisper) + pyannote & Yes & \textbf{R1}: Whisper-based, local, Apr [D] \\
\addlinespace[1.2pt]
Zoom transcription & Proprietary ASR + federated LLMs & Not named per meeting & Partial & \textbf{R1}: [D]\newline \textbf{R3}: [D] \\
\addlinespace[1.2pt]
Word transcription & Cloud speech recognition (Azure) & Azure speech-to-text (model not named) & Partial & \textbf{R1}: [D] \\
\addlinespace[3pt]
\multicolumn{5}{@{}l}{\textit{Generative speech and music}} \\*
Speechify & Neural text-to-speech & Simba 3.0 / 3.2 & Partial & \textbf{R3}: [R] \\
\addlinespace[1.2pt]
Suno & Generative music & v5, v5.5 & Partial & \textbf{R1}: free tier, v4.5-all (est.) [P] \\
\addlinespace[3pt]
\multicolumn{5}{@{}l}{\textit{Writing, translation, workspace}} \\*
DeepL Pro & Translation LLM & Next-gen (no version) & Partial & \textbf{R4}: [D] \\
\addlinespace[1.2pt]
Grammarly & Proprietary NLP + third-party LLM & Not named & Partial & \textbf{R1}: [W]\newline \textbf{R3}: [W]\newline \textbf{R5}: [W] \\
\addlinespace[1.2pt]
Notion AI & Multi-vendor LLM agents & User-selectable & Partial & \textbf{R1}: Jan--Apr, then replaced by Claude + Notion MCP [O] \\
\bottomrule
\end{tabular}
\par
\raggedright
\textbf{Task codes} (as in Figure~\ref{fig:aipipeline}):
\textbf{I} ideation and framing;
\textbf{L} literature search;
\textbf{R} reading and synthesis;
\textbf{M} methods and research materials;
\textbf{P} data collection (e.g., AI as a probe with participants);
\textbf{D} data preparation (transcription, translation, preparing data for analysis);
\textbf{Q} qualitative analysis;
\textbf{N} quantitative analysis;
\textbf{W} writing;
\textbf{F} figures and visuals;
\textbf{O} project management.
\par
\end{table}
\clearpage

%
%
%

\definecolor{apBrtwo}{HTML}{6B7A8F}   
\definecolor{apBrtwoH}{HTML}{535F75}
\definecolor{apBai}{HTML}{5FA587}     
\definecolor{apBaiH}{HTML}{559971}
\definecolor{apBdiary}{HTML}{A0632F}  
\definecolor{apBdiaryH}{HTML}{8A4A14}
\definecolor{apBgrey}{HTML}{555555}
\definecolor{apBhead}{HTML}{F0F0F0}
\definecolor{apBband}{HTML}{F7F7F7}

\newsavebox{\apBbody}
\newsavebox{\apBfirst}
\newlength{\apBroom}
\newcommand{\apBdraw}[1]{%
  \nointerlineskip
  \hbox{{\color{\apBcolor}\vrule width \apBbar}\kern8pt\box#1}%
}
\newenvironment{apBpanel}[3]{%
  \par\vskip\medskipamount%
  \def\apBcolor{#1}\def\apBbar{#3}%
  \setbox\apBbody=\vbox\bgroup
    \hsize=\dimexpr\linewidth-#3-8pt\relax
    \linewidth=\hsize
    \setlength{\parindent}{0pt}\setlength{\parskip}{4pt}%
    \small\normalcolor\noindent{\bfseries\textcolor{#1H}{#2}}\par\nobreak
}{%
    \par
  \egroup
  \setlength{\apBroom}{\dimexpr\pagegoal-\pagetotal-\pagedepth-\baselineskip\relax}%
  \ifdim\apBroom>4\baselineskip
    \ifdim\dimexpr\ht\apBbody+\dp\apBbody\relax>\apBroom
      \splittopskip=0pt
      \setbox\apBfirst=\vsplit\apBbody to \apBroom
      \setbox\apBfirst=\vbox{\unvbox\apBfirst}%
      \apBdraw{\apBfirst}\pagebreak
    \fi
  \fi
  \apBdraw{\apBbody}%
  \par\vskip\medskipamount%
}
\newenvironment{apBexhibit}[2]{\begin{apBpanel}{#1}{#2}{2.2pt}}{\end{apBpanel}}
\newenvironment{apBinfo}[2]{\begin{apBpanel}{#1}{#2}{1.2pt}}{\end{apBpanel}}

\newcommand{\apBnote}[1]{\par\nopagebreak{\small\itshape\normalcolor #1}\par\vskip 6pt}
\newcommand{\apBtnote}[1]{\par\vskip 4pt{\raggedright\small\normalcolor #1\par}\vskip 4pt}

\newcommand{\apBsq}[1]{\textcolor{#1}{\rule{1.3ex}{1.3ex}}}
\newcommand{\apBex}[3]{\mbox{\apBsq{#1}~\textbf{\textcolor{#1H}{#2}}~#3}}
\newcommand{\apBomit}{[\ldots]}

\newcommand{\apBsp}[2]{\href{https://scispace.com/papers/#1?utm_source=chatgpt}{#2}}

\newcolumntype{L}[1]{>{\raggedright\arraybackslash}p{#1}}
\newcolumntype{C}[1]{>{\centering\arraybackslash}p{#1}}
\newcommand{\apBtbl}{\setlength{\tabcolsep}{5pt}\renewcommand{\arraystretch}{1.28}}
\newcommand{\apBhd}{\rowcolor{apBhead}}

\setcounter{table}{0}
\renewcommand{\thetable}{B\arabic{table}}

\section{AI-Assisted Literature Search: An Autoethnographic Record}
\label{app:r2-litsearch}
\label{app:B}

\subsection{Purpose and Sources}

This appendix documents R2's AI interactions during an early-stage literature search (December 2025--February 2026), as part of a longer literature review. It focuses on the interactions themselves: R2's prompts and inputs, the AI outputs, R2's responses, and R2's diary notes. It is not a complete transcript, which would be impractical given the extended and iterative interactions. Shifts in workflow, tensions, and labor estimates are summarized in Figure~\ref{fig:trajectory-r2} of the paper; the sections below align with Figure~\ref{fig:trajectory-r2}, and Table~\ref{tab:B1} indexes every exhibit.

\textbf{Sources and editing.} Prompts and AI outputs are reproduced verbatim from chat histories, except that \apBomit{} marks omissions for brevity and anonymity, E1 is paraphrased, and E3 and E5 are lightly edited for grammar. Diary notes were written during the study and retrospective notes afterwards. The GPT-5.2 model (Plus plan) had SciSpace integrated, so exhibits name ChatGPT only.

\begin{apBexhibit}{apBdiary}{Retrospective reflection}
My interests were sprawling and lacked theoretical depth, while time and access to expert guidance were limited. Through AI, I sought both efficient literature discovery and a form of intellectual mentorship: where to start, which concepts and theories to investigate, and how to develop my research questions. Verification was at times productive, but it was laborious and not equivalent to focused reading.
\end{apBexhibit}

\begin{table}[htbp]
\centering\footnotesize
\caption{Exhibits (documented AI interactions), by literature search step.}
\label{tab:B1}
\Description{The three columns link each step of R2's literature search to its date and numbered exhibits. Text labels and colored squares distinguish R2's prompts, inputs, and replies (blue-gray), AI outputs (green), and diary and retrospective notes (brown). Exhibits E1 through E7 cover tool comparison, iterative prompting, and review in December 2025. Step 2 has no exhibits because R2 curated the literature independently without AI. In February 2026, E8 through E12 cover conceptual organization and E13 through E19 cover retrieval, selective engagement, and verification.}
\raggedright
\textbf{Key to exhibit colors:}\quad
\apBsq{apBrtwo}~R2's prompts, inputs, and responses\quad
\apBsq{apBai}~AI output\quad
\apBsq{apBdiary}~R2's diary and retrospective notes\par\vskip 3pt
\apBtbl
\begin{tabular}{>{\bfseries}L{0.25\linewidth} L{0.17\linewidth} L{\dimexpr\linewidth-0.25\linewidth-0.17\linewidth-6\tabcolsep\relax}}
\toprule
\apBhd \textbf{Step} & \textbf{Date} & \textbf{Exhibits}\\
\midrule
\multicolumn{3}{l}{\cellcolor{apBband}\textbf{Discovery and curation}}\\
1a. Tool comparison & Dec 23, 2025 & \apBex{apBrtwo}{E1}{Prompt (paraphrased)}\quad \apBex{apBdiary}{E2}{Diary note}\\
1b. Iterative prompting & Late Dec 2025 & \apBex{apBrtwo}{E3}{Prompt}\quad \apBex{apBai}{E4}{AI output}\quad \apBex{apBrtwo}{E5}{Prompt}\quad \apBex{apBai}{E6}{AI output}\\
1c. Review & Late Dec 2025 & \apBex{apBdiary}{E7}{Retrospective note}\\
2. Independent curation & Late Dec 2025--Jan 2026 & \textcolor{apBgrey}{--- (no AI)}\\
\midrule
\multicolumn{3}{l}{\cellcolor{apBband}\textbf{Conceptual organization}}\\
3. Conceptual organization & Early Feb 2026 & \apBex{apBrtwo}{E8}{Prompt + inputs (Table~\ref{tab:B2})}\quad \apBex{apBdiary}{E9}{Diary note}\quad \apBex{apBrtwo}{E10}{Researcher replies}\quad \apBex{apBai}{E11}{AI output, revised by R2}\quad \apBex{apBdiary}{E12}{Diary notes}\\
\midrule
\multicolumn{3}{l}{\cellcolor{apBband}\textbf{Simplified retrieval and assessment}}\\
4. Simplified retrieval & Feb 4, 2026 & \apBex{apBrtwo}{E13}{Prompt}\quad \apBex{apBai}{E14}{AI output: clarifying questions}\quad \apBex{apBrtwo}{E15}{Researcher reply}\quad \apBex{apBai}{E16}{AI output: ``top ten'' (Table~\ref{tab:B3})}\\
5. Selective engagement & Feb 4, 2026 & \apBex{apBai}{E17}{AI output: five themes}\\
6. Verification & Feb 5--mid-Feb 2026 & \apBex{apBrtwo}{E18}{Prompt}\quad \apBex{apBai}{E19}{AI output: justifications (Table~\ref{tab:B4})}\\
\bottomrule
\end{tabular}
\apBtnote{Note: Verification findings for E16 and E19 are in Table~\ref{tab:B5}; tensions linking exhibits are in Table~\ref{tab:B6}.}
\end{table}

\subsection{Discovery and Curation (Steps 1--2, Late December 2025--January 2026)}

\paragraph{Step 1. Literature discovery.}

\noindent\textbf{\textit{1a. Tool comparison.}} R2 posed one short, exploratory question to four tools, reviewed their outputs, and skimmed selected sources before choosing ChatGPT (about 3 hours).

\begin{apBexhibit}{apBrtwo}{E1\quad Prompt 1 (paraphrased), sent to Google AI Overviews, Claude (free), ChatGPT, and Elicit (free) on December 23, 2025}
Which authors and bodies of scholarship have built on two foundational works on collective action and commons governance, Olson's \textit{The Logic of Collective Action} (1965) and Ostrom's \textit{Governing the Commons} (1990)?
\end{apBexhibit}
\apBnote{Paraphrased at the researcher's discretion; the original was a single-sentence question naming both works.}

\begin{apBexhibit}{apBdiary}{E2\quad Diary note on Elicit, December 23, 2025}
Gave me 50 ``most relevant'' sources. This list was useful only because I had spent time (\textasciitilde 2 hrs) reviewing results from the earlier three searches (Google AI Overviews, ChatGPT, Claude), so I could skim the sources with some semblance of discernment. Elicit gave many ``lit review'' type papers, which in theory would be useful, except I still wasn't clear whether they are ``worth my time'' \apBomit
\end{apBexhibit}

\noindent\textbf{\textit{1b. Iterative prompting.}} R2 then asked ChatGPT for literature relevant to R2's research context and refined the request over two prompts (about 3 hours).

\begin{apBexhibit}{apBrtwo}{E3\quad Prompt 2, ChatGPT, late December 2025 (edited for grammar)}
Based on your results, the domains I'm interested in are the following, with a niche focus on the newer branch related to knowledge commons and digital commons, because data and data governance are becoming influential. Domains: knowledge commons / digital commons (a newer, very active branch); the SES (social-ecological systems) framework and diagnostic governance; Critical Institutional Analysis and Development (CIAD); polycentric and place-based governance and markets; and collective action as a micro-social and formal theory problem, with a focus on rewards/accountability, critical mass models (social and ecological tipping points), and mobilizing larger groups through critical-mass dynamics.

I want a core list of 15--25 works and a separate list of at least 10 books/academic anthologies (the books can be cross-listed with the 15--25 key works). I prefer works that can inform my own research interests in agriculture and environmental management, with relevance to the U.S. if possible. Some topics are global or hyperlocal, which is fine so long as the insights can be extended to my own research context.
\end{apBexhibit}

\begin{apBexhibit}{apBai}{E4\quad AI output to Prompt 2 (excerpt)}
This is a great, very coherent niche---and it aligns tightly with your interests in \apBomit. Below is a curated, theory-forward but applied list designed to be useful for research framing, not just canonical coverage.

I've organized it in three layers:
\begin{enumerate}[leftmargin=1.6em, nosep]
\item Core List (20 works) -- articles + book chapters that together form a conceptual spine
\item Books \& Academic Anthologies (12 total) -- many cross-listed with the core list
\item How these bodies of work ``talk to each other'' (explicit bridges for agriculture \& data governance)
\end{enumerate}
\apBomit

\textbf{A. Knowledge Commons \& Digital Commons (data, infrastructure, MRV relevance)}
\begin{enumerate}[leftmargin=1.6em, nosep]
\item Governing Knowledge Commons --- Foundational. Translates Ostrom's logic to data, science, and information infrastructures. Crucial for thinking about \apBomit.
\end{enumerate}
\apBomit
\begin{enumerate}[leftmargin=1.6em, start=4, nosep]
\item Knowledge Commons as Infrastructure --- Helps you argue that MRV systems are infrastructural governance objects, not neutral tools.
\end{enumerate}
\apBomit

\textbf{E. Collective Action, Incentives \& Critical Mass Models}

\apBomit
\begin{enumerate}[leftmargin=1.6em, start=20, nosep]
\item Tipping Points in Social Systems --- Bridges critical mass theory with contemporary network science---great for linking social + ecological tipping points.
\end{enumerate}
\apBomit

\textbf{Optional next step} --- If you'd like, I can: Propose a 10-week reading sequence; Help you map these readings onto your domains of interest; Or identify where to position your research into this literature
\end{apBexhibit}
\apBnote{The full output listed 20 core works and 12 books by title only, without authors or publication years.}

\begin{apBexhibit}{apBrtwo}{E5\quad Prompt 3, late December 2025 (edited for grammar)}
Could you create a new book-only list that is more contemporary, published in 2000 or later? It should still focus on social-ecological systems thinking, polycentric and regional/bioregional governance, critical institutional analysis, incentives, critical mass and community-based collective action, and especially knowledge and data commons, with a focus on natural climate solutions and/or food systems and environmental resources. I want readings that can theoretically guide the conceptual framework of my own research on agri-environmental governance in the US and the food system transition toward sustainable agriculture. 10--15 books again?
\end{apBexhibit}

\begin{apBexhibit}{apBai}{E6\quad AI output to Prompt 3 (excerpt)}
Here's a book-only, year 2000+ list (14 titles) tuned to your themes: \apBomit

\textbf{Knowledge \& data commons (your niche anchor)}
\begin{enumerate}[leftmargin=1.6em, nosep]
\item Frischmann, Madison \& Strandburg (eds.). Governing Knowledge Commons (2014). A direct ``Ostrom-for-data'' framework; ideal for theorizing MRV platforms, \apBomit{} and institutional design for knowledge infrastructures.
\end{enumerate}
\apBomit
\begin{enumerate}[leftmargin=1.6em, start=3, nosep]
\item Sanfilippo, Frischmann \& Strandburg (eds.). Governing Privacy in Knowledge Commons (2021). Crucial if you want a governance lens on privacy, consent, and data stewardship---directly relevant to \apBomit.
\end{enumerate}
\apBomit
\begin{enumerate}[leftmargin=1.6em, start=10, nosep]
\item McKeon. Food Security Governance: Empowering Communities, Regulating Corporations (2015). Strong for food-system governance and corporate power; useful for conceptualizing \apBomit{} rights/justice dimensions in transitions.
\end{enumerate}
\apBomit

\textbf{If you want, I can also} --- turn this into a reading sequence (what to read first, what to skim, what to mine for your conceptual framework), or produce a one-page concept map that links these books to your research objects (\ldots).
\end{apBexhibit}
\apBnote{Each entry ended with a source label, some naming publishers (e.g., OUP Academic, Cambridge University Press \& Assessment) and others retailers (e.g., Amazon, Better World Books).}

\noindent\textbf{\textit{1c. Review.}} R2 reviewed and digested the outputs, skimming key recommended references outside the AI tool (about 4 hours), revisiting personal reference collections, coursework, and academic syllabi.

\begin{apBexhibit}{apBdiary}{E7\quad Retrospective note on E4 and E6}
I did not like how the outputs end with enticing next steps that go far beyond what I explicitly asked for; it is tempting to get ahead of yourself. Feeling overwhelmed, I ignored them, and did not engage further.
\end{apBexhibit}

\paragraph{Step 2. Independent curation.}
R2 disengaged from the AI tool, and over multiple days, screened AI-recommended books and pursued citation chaining. The result was a list of over 100 works, but little clarity or confidence about what to prioritize. Its themes became the input for Step~3 (Table~\ref{tab:B2}).

\subsection{Conceptual Organization (Step 3, Early February 2026)}

R2 returned to ChatGPT to refine thematic categories, identify literature gaps, and identify core works. The session was ultimately abandoned after yielding limited clarity. E8, E10, and E11 derive from AI-generated text copied into R2's diary before the original chat was deleted in angst.

\begin{apBexhibit}{apBrtwo}{E8\quad Prompt (excerpt), ChatGPT, early February 2026, submitted with the inputs in Table~\ref{tab:B2}}
I have a draft list, but it seems like there are gaps, and I want to know 1) specific additional references to improve my list. 2) specific categories of academic fields, authors, or conceptual topics that I should generally hone in on to strengthen my list and/or fill the gaps.
\end{apBexhibit}

\begin{table}[htbp]
\centering\footnotesize
\caption{Researcher-generated inputs supplied to ChatGPT with E8 (abridged).}
\label{tab:B2}
\Description{R2 independently developed the two frameworks shared with ChatGPT alongside the prompt in E8. The left column lists nine themes R2 used to organize more than 100 works, including collective action, the political economy of food, and knowledge and data commons. The right column asks how collective action can support socially inclusive and ecologically sensitive transitions rooted in local communities. Four guiding questions explore unequal power, political economy and territorial governance, spaces for collective regeneration, and when data and indicators help or hinder coordination and learning.}
\apBtbl
\begin{tabular}{L{0.40\linewidth} L{\dimexpr\linewidth-0.40\linewidth-4\tabcolsep\relax}}
\toprule
\apBhd \textbf{Literature themes (+ over 100 thematically organized works)} & \textbf{Overarching objective and guiding research questions}\\
\midrule
\begin{minipage}[t]{\linewidth}\begin{enumerate}[leftmargin=1.6em, nosep]
\item Seminal works on the commons and collective action
\item Theories on common-pool resources, institutional diversity, and critical institutionalism
\item Ecological economics
\item Global and US political economy of food
\item Knowledge and data commons
\item Incentives: MRV and public-private models
\item Agri-environmental governance approaches
\item Sustainability transitions
\item Science and agriculture
\end{enumerate}\end{minipage}
&
\begin{minipage}[t]{\linewidth}
\textit{How can collective action across difference enable place-based, socially inclusive, and ecologically sensitive transitions when datafication and corporate structures threaten relational and territorially embedded governance?}\par\vskip 3pt
1. How can actors with conflicting interests and asymmetric power build durable collective action?\par\vskip 3pt
2. How does political economy shape sustainability transitions, and how does territorial governance differ from other approaches?\par\vskip 3pt
3. How are spaces for collective regeneration created?\par\vskip 3pt
4. When do data and indicators enable coordination and learning, and when do they undermine it?
\end{minipage}\\
\bottomrule
\end{tabular}
\apBtnote{Note: Both frameworks were developed independently by R2. Sub-themes and sub-questions are omitted, and the research questions are shortened, for legibility and anonymity. MRV = measurement, reporting, and verification.}
\end{table}

\begin{apBexhibit}{apBdiary}{E9\quad Diary note on ChatGPT's follow-up questions, early February 2026}
I was asked several follow up questions about my normative stance on terminologies and end goals, which is something I valued for making me think about my own opinions and priority objectives (i.e., what is the disciplinary expectation, what kind of case anchors, geographic scope, positioning of certain ideas, etc.). This may have been the most helpful aspect of this whole process.
\end{apBexhibit}
\apBnote{ChatGPT's five follow-up questions were not preserved; their topics can be inferred from R2's answers (E10).}

\begin{apBexhibit}{apBrtwo}{E10\quad Researcher answers to ChatGPT's follow-up questions (excerpt), early February 2026}
\apBomit

3) I'm not sure which is better -- it seems that the end goal is to support a transition phase \apBomit, and questioning how \apBomit{} can occur, \apBomit{} to not only undergo transition but continue along the pathway toward truly regenerative, agroecological, transformed.

\apBomit

5) Regeneration is contested, but I use the term to imply discontent with the term sustainability which is devoid of questioning status-quo supply-demand conditions (i.e., sustaining the unsustainable system), but my term is less political than agroecology which is strongly political. I interpret regeneration as centered on holistic soil health principles, practices, and their beneficial outcomes holistically together, that can contribute to socio-economic outcomes that go against monoculture industrialization and unequitable and unjust models of food production.
\end{apBexhibit}
\apBnote{Answers 1, 2, and 4 are omitted and answer 3 is abridged, for anonymity.}

\begin{apBexhibit}{apBai}{E11\quad AI output, as revised by R2 for an hour, early February 2026}
{\small\itshape\textcolor{apBaiH}{Only pillar B is shown, for anonymity.}}\par\vskip 3pt
\textbf{The ``fields/bodies of scholarship'' to hone in on (your pillars)}

A. \apBomit

B. Territorial / place-based development + economic geography

Proximity / relational economic geography (geographic + institutional + cognitive proximity). Link to: (Boschma, 2005).

Regional development, ``new regionalism,'' neo-endogenous rural development, clusters/districts, infrastructure, path dependency.

Keywords to structure your reading: regional imaginaries, agglomeration, institutional thickness, territorial cohesion, place-based policy mixes.

C. \apBomit\quad D. \apBomit\quad E. \apBomit\quad F. \apBomit\quad G. \apBomit

\apBomit
\end{apBexhibit}
\begin{apBinfo}{apBai}{Full output in E11: overload}
Despite an hour of revisions, R2's copy of the AI output runs about 130 lines:
\begin{itemize}[leftmargin=1.4em, nosep]
\item Pillars A--G: 17 lines of fields, concepts, and keywords
\item ``Specific additional references to fill gaps'': four clusters, 17 items
\item ``Targeted add-ons to fix your two weak sections fast'': 9 sub-sections
\item ``Your Outline (ready to use structure)'': parts I--VII with 32 sub-points; part V was lettered A, B, C, D, A, B, X, C
\end{itemize}
\end{apBinfo}

\begin{apBexhibit}{apBdiary}{E12\quad Diary notes on E11, early February 2026 (two entries, abridged)}
I received A LOT in one output. AND NUMBERING IS WRONG/NONSENSICAL. \apBomit{} I had forgotten about proximity as a concept, so I was grateful that ChatGPT brought it to my attention \apBomit. It also re-elevated other key concepts from my notes that I had failed to include in my list, such as neo-endogenous rural development. This did an unexpectedly helpful job of flagging my mental gaps. But ChatGPT failed to organize my list of references, or to identify other external sources, into a logical flow. \apBomit

While interacting with it I felt I was making progress and refinement, but once I stepped back and looked at the revisions and output\ldots{} I did not feel any clearer or more confident about direction and focus.
\end{apBexhibit}

\subsection{Simplified Retrieval and Assessment (Steps 4--6, February 2026)}

\paragraph{Step 4. Simplified retrieval.}
R2 abandoned the conceptual organization exercise, lowered expectations, and sent a short, loosely specified prompt (about 1 hour). R2 considered this irresponsible but was exasperated and wanted to ``start over.''

\begin{apBexhibit}{apBrtwo}{E13\quad Prompt, February 4, 2026}
What are highly cited academic articles on the topic of the political economy of food and agriculture and agri-environmental and food system governance? From the most reputable journals. From the year 2015-2025. I want your best attempt at the top 10 articles. ask clarifying questions if needed.
\end{apBexhibit}

\begin{apBexhibit}{apBai}{E14\quad AI output: clarifying questions, ChatGPT, February 4, 2026}
\apBomit

To fine-tune the search for your top 10 list, could you please clarify the following?

\textbf{Clarifying Questions}
\begin{enumerate}[leftmargin=1.6em, nosep]
\item Scope focus: Do you want articles that primarily focus on: (a) Global/national political economy (e.g., state, markets, corporations, trade, power relations in agri-food systems), (b) Agri-environmental governance (e.g., sustainability policies, agri-environmental schemes, climate-smart agriculture, governance of biodiversity and land use), or a blend of both (i.e., intersections of power, markets, and environmental governance in food systems)?
\item Disciplinary emphasis: Should I prioritize journals in: Political economy / sociology (e.g., Journal of Peasant Studies, World Development, Global Environmental Politics), Environmental policy and governance (e.g., Global Environmental Change, Ecological Economics), Or a mix of both (cross-disciplinary)?
\item Article type: Are you most interested in: Empirical case studies, Theoretical or conceptual syntheses, Or highly cited review / framework papers that are foundational to the field?
\item Output format: Would you prefer the output as a: Structured table (with citation, journal, year, and short annotation), or A narrative list with summaries and citation links?
\end{enumerate}
Once you answer these, I can query the academic databases (2015--2025) and compile a top 10, citation-weighted, journal-ranked list from the most reputable sources --- including World Development, Journal of Peasant Studies, Global Environmental Change, Ecological Economics, Food Policy, Global Food Security, and Nature Food.

Would you like me to prioritize theoretical/conceptual influence (e.g., works shaping the discourse) or empirical impact (e.g., case studies that changed policy or governance practice)?
\end{apBexhibit}
\apBnote{The opening paragraph is omitted, and sub-options shown as bulleted lists in the original are run in for space. The clarifying questions again helped R2 articulate research interests, and R2 was reassured when ChatGPT named a specialized but respected journal, the Journal of Peasant Studies.}

\begin{apBexhibit}{apBrtwo}{E15\quad Researcher reply to E14, February 4, 2026}
\begin{enumerate}[leftmargin=1.6em, nosep]
\item b and a blend of both
\item a mix of both. ratio of 40\% political economy/sociology and 60\% environmental policy and governance
\item theoretical/conceptual syntheses AND highly cited review/framework papers. empirical case studies only include if they are heavily cited and had big impact in the field/discipline
\item output format preference: both.
\end{enumerate}
\end{apBexhibit}
\apBnote{Choosing both output formats preceded the table (E16) and the narrative thematic classification (E17).}

\begin{table}[htbp]
\centering\footnotesize
\caption{(E16) ChatGPT's ``top ten'' recommendations, as generated (February 4, 2026).}
\label{tab:B3}
\Description{R2 requested highly cited articles published between 2015 and 2025 on the political economy and governance of food and agriculture. The four columns give the item number, source details, key insight, and citation count for each of ChatGPT's ten recommendations. Each title links to SciSpace. ChatGPT reported one citation each for items 5 and 7 and listed 2011 as the publication year for item 9. Dashes indicate missing citation counts for items 6 and 8. Table B5 presents R2's verification of the recommendations.}
\apBtbl
\begin{tabular}{>{\bfseries}C{0.04\linewidth} L{0.36\linewidth} L{\dimexpr\linewidth-0.04\linewidth-0.36\linewidth-0.08\linewidth-8\tabcolsep\relax} C{0.08\linewidth}}
\toprule
\apBhd \textbf{No.} & \textbf{Source} & \textbf{Key Insight} & \textbf{Citations}\\
\midrule
1 & \apBsp{governing-food-and-agriculture-in-a-warming-world-zk3pxi6gwr}{\textbf{``Governing Food and Agriculture in a Warming World''}} --- Newell, Taylor \& Touni (2018), \textit{Global Environmental Politics} & Pioneering study linking \textbf{climate-smart agriculture} governance with global political economy; unpacks multi-scalar power relations in CSA policy translation. & 22\\
\addlinespace[3pt]
2 & \apBsp{the-political-economy-of-food-2yq0yttvdv}{\textbf{``The Political Economy of Food''}} --- Harris, Anderson, Cl\'ement \& Nisbett (2019), \textit{IDS Bulletin} & Comprehensive conceptual synthesis of \textbf{power in food systems}; defines political economy lenses across food-health nexus, consumption politics, and agroecology. & 28\\
\addlinespace[3pt]
3 & \apBsp{reinvigorating-a-political-ecology-of-the-global-agri-food-2nm8givp0p}{\textbf{``Reinvigorating a Political Ecology of the Global Agri-Food System''}} --- K\"opke (2021), \textit{Fennia: International Journal of Geography} & Critical review bridging \textbf{political ecology and agri-food political economy}; identifies seven research clusters and advocates synthesis with world-ecology theory. & 14\\
\addlinespace[3pt]
4 & \apBsp{envisioning-new-horizons-for-the-political-economy-of-4c8o79q1xo}{\textbf{``Envisioning New Horizons for the Political Economy of Sustainable Food Systems''}} --- Duncan, Levkoe \& Moragues-Faus (2019), \textit{IDS Bulletin} & Conceptual paper from the IPES-Food network proposing future research on \textbf{democratic governance, knowledge systems, and sustainable food transitions}. & 16\\
\addlinespace[3pt]
5 & \apBsp{political-economy-of-agriculture-and-food-policy-in-africa-1lro4mya2j}{\textbf{``Political Economy of Agriculture and Food Policy in Africa''}} --- Resnick (2024), \textit{Annual Review of Resource Economics} & State-of-the-art review on African food policy governance; connects \textbf{state structures, societal interests, and international pressures} in agri-food policymaking. & 1\\
\addlinespace[3pt]
6 & \apBsp{strengthening-the-governance-of-food-systems-for-nutrition-3n9ovxo41od3}{\textbf{``Strengthening the Governance of Food Systems for Nutrition in Africa''}} --- Thow et al. (2024), \textit{Public Health Nutrition} & Comparative political economy analysis of \textbf{nutrition governance} in Ghana and South Africa; identifies barriers to multi-sectoral policy coherence. & ---\\
\addlinespace[3pt]
7 & \apBsp{food-and-the-global-political-economy-418vmpj0lr}{\textbf{``Food and the Global Political Economy''}} --- Powers (2021), \textit{Ethics \& International Affairs} & Normative exploration of \textbf{human rights, justice, and ecological sustainability} within global food markets; calls for rethinking governance through equity frameworks. & 1\\
\addlinespace[3pt]
8 & \apBsp{food-and-nutrition-un-governance-des-governacao-da-2bm82yx8im}{\textbf{``Food and Nutrition (Un)Governance''}} --- Sarmento (2016), \textit{Brazilian Bulletin of Resources} & Theoretical framing of \textbf{(un)governance} in food and nutrition security; emphasizes contradictions in institutional coordination and state accountability. & ---\\
\addlinespace[3pt]
9 & \apBsp{the-political-economy-of-global-food-governance-1aluofz3li}{\textbf{``The Political Economy of Global Food Governance''}} --- Grant (2011, influential through 2015--2020), \textit{International Studies Review} & Integrates debates on \textbf{biotechnology, corporate power, and global agrifood regulation}; foundational for current food governance studies. & 4\\
\addlinespace[3pt]
10 & \apBsp{towards-a-political-economy-of-food-3w18mye660}{\textbf{``Towards a Political Economy of Food''}} --- Fine (reissued 2019), \textit{Review of International Political Economy} & Seminal theoretical base; reconceptualizes food as a \textbf{system of provision} linking production, consumption, and power. Still highly cited and foundational. & 105\\
\bottomrule
\end{tabular}
\apBtnote{Note: Reproduced as generated, including bold text, column headings, and bibliographic details; errors are documented in Table~\ref{tab:B5}. Every title linked to a SciSpace page ending in \textit{?utm\_source=chatgpt}: evidence that ChatGPT drew on SciSpace here, although nothing else in the exchange said so.}
\end{table}

\clearpage
\paragraph{Step 5. Selective engagement.}
ChatGPT also classified the ten articles into five themes (E17). Without having read the articles, R2 chose to disregard the themes, concerned that they might oversimplify the literature or anchor interpretation.

\begin{apBexhibit}{apBai}{E17\quad AI output: thematic classification, ChatGPT, February 4, 2026}
\textbf{Key Thematic Threads}
\begin{itemize}[leftmargin=1.4em, nosep]
\item Power and Governance --- Corporate capture, state roles, and transnational networks in shaping agricultural policy (Harris et al. 2019; Newell et al. 2018).
\item Sustainability Transitions --- Governance innovations for sustainable food systems (Duncan et al. 2019).
\item Global South Perspectives --- Political economy analyses emphasizing African contexts (Resnick 2024; Thow et al. 2024).
\item Political Ecology Integration --- Linking environmental governance and food system power relations (K\"opke 2021).
\item Normative Justice and Rights --- Ethical and rights-based framings of global food governance (Powers 2021).
\end{itemize}
\end{apBexhibit}
\apBnote{The five themes cited seven of the ten recommendations (\#1--\#7); \#8--\#10 were not assigned to any theme.}

\paragraph{Step 6. Verification.}
R2 then asked ChatGPT to justify each selection (E18--E19) and verified all ten, checking citation counts, publication venue, relevance, and author background, and tracing related works through Google Scholar and Web of Science (Table~\ref{tab:B5}).

\begin{apBexhibit}{apBrtwo}{E18\quad Prompt, ChatGPT, February 5, 2026}
justify each of the 10 selections in table format
\end{apBexhibit}

\begin{table}[htbp]
\centering\footnotesize
\caption{(E19) ChatGPT's justification of its ``top ten'' selections, as generated on February 5, 2026 (excerpt: \#1, \#8, and \#10), with R2's comments.}
\label{tab:B4}
\Description{The four columns give the recommendation number, paper and year, ChatGPT's justification, and R2's critique. Underlining marks the phrases R2 discusses. For item 1, R2 noted that ChatGPT omitted the Kenya case study. R2 found modest citation counts despite ChatGPT's claim of frequent citation and still valued the paper's methodology. For item 8, R2 identified an incorrect journal name and questioned ChatGPT's claim that the paper was often cited in Latin American debates. For item 10, R2 questioned whether a 2019 reissue met the date criterion and noted that ChatGPT provided no evidence for its claim that the work shaped all subsequent frameworks in the field.}
\apBtbl
\begin{tabular}{C{0.04\linewidth} L{0.19\linewidth} L{\dimexpr\linewidth-0.04\linewidth-0.19\linewidth-0.27\linewidth-8\tabcolsep\relax} L{0.27\linewidth}}
\toprule
\apBhd \textbf{No.} & \textbf{Paper (Year)} & \textbf{Justification (Scholarly Relevance \& Influence)} & \textbf{R2's critique of AI justification}\\
\midrule
1 & Governing Food and Agriculture in a Warming World -- Newell, Taylor \& Touni. \textit{Global Environmental Politics} (2018) &
\textbf{Why it matters:} \ul{Central theoretical contribution} bridging climate governance and political economy of agriculture. Introduces a multi-scalar framework for analyzing climate-smart agriculture (CSA) governance, showing how power asymmetries shape global-local implementation. \ul{Frequently cited} for linking environmental policy and agrarian political economy. &
Omitted that the article is built on a Kenya case study. Citation counts were modest (GS: 43; WoS: 19). R2 still found it methodologically inspiring.\\
\addlinespace[4pt]
8 & Food and Nutrition (Un)Governance -- Sarmento. \ul{Brazilian Bulletin of Resources} (2016) &
\textbf{Why it matters:} Conceptual exploration of ``(un)governance'' in food and nutrition security. Offers critical Southern perspective on state-market failures in agri-food governance. \ul{Often cited in Latin American debates} on food sovereignty and policy incoherence. &
Journal misidentified: the article appeared in \textit{Journal Biomedical and Biopharmaceutical Research}, outside R2's field. The regional framing was misleading, and gave no citation count. The justification did not mention the author's relevant expertise, which R2 found independently.\\
\addlinespace[4pt]
10 & Towards a Political Economy of Food -- Fine. \textit{Review of International Political Economy} (\ul{reissued 2019}) &
\textbf{Why it matters:} Canonical text establishing the ``systems of provision'' approach, reconceptualizing food through production--consumption linkages. \ul{Remains among the most cited works in the field.} Serves as the intellectual foundation for \ul{all later political economy of food frameworks} (including Harris et al. 2019). &
An older work reissued in 2019, so its eligibility for the requested 2015--2025 window is unclear. The sweeping claim (``all later \ldots{} frameworks'') is not supported in the output.\\
\bottomrule
\end{tabular}
\apBtnote{Note: Justifications are reproduced as generated; the original Paper and Journal / Year columns are combined for space, and the title emoji is omitted. Underlined phrases are those addressed in R2's comments. Rows \#2--\#7 and \#9 are omitted; their justifications follow the same pattern of confident claims about influence and citation without supporting evidence.}
\end{table}

\begin{table}[htbp]
\centering\footnotesize
\caption{Researcher verification of ChatGPT's ``top ten'' (Tables~\ref{tab:B3}--\ref{tab:B4}).}
\label{tab:B5}
\Description{Each of the ten rows gives the recommendation number from Table B3, the authors and year, and R2's assessment. A plus sign marks a benefit. A dash marks an error, limitation, or concern. R2 identified benefits in items 1, 2, 3, and 8 and raised concerns about every item except 3. For example, R2 questioned the source of the citation count for item 1 but valued how the paper linked local findings to broader theories of food system politics.}
\apBtbl
\begin{tabular}{C{0.04\linewidth} L{0.24\linewidth} L{\dimexpr\linewidth-0.04\linewidth-0.24\linewidth-6\tabcolsep\relax}}
\toprule
\apBhd \textbf{\#} & \textbf{AI-recommended} & \textbf{R2's assessment: (+) benefits; (--) errors, limitations, or concerns}\\
\midrule
1 & Newell, Taylor \& Touni (2018) & (--) Citation-count provenance unclear: GS: 43; WoS: 19.\par\vskip 3pt (--) Unexplained exclusion: Newell \& Taylor (2018), a closely related article in \textit{The Journal of Peasant Studies}, had a higher journal impact score and substantially more citations (GS: 266).\par\vskip 3pt (+) Methodologically inspiring: linked place-based findings to broader theories of food system politics.\\
\addlinespace[3pt]
2 & Harris et al. (2019) & (--) Same journal issue as \#4; no rationale established for including both.\par\vskip 3pt (+) Legitimate, salient, and inspiring.\\
\addlinespace[3pt]
3 & K\"opke (2021) & (+) Legitimate, salient, and inspiring.\\
\addlinespace[3pt]
4 & Duncan, Levkoe \& Moragues-Faus (2019) & (--) Concentrated sourcing: same journal issue as \#2; this (\#4) was less useful.\\
\addlinespace[3pt]
5 & Resnick (2024) & (--) Only one reported citation despite request for highly cited work.\par\vskip 3pt Unexplained geographic concentration: Africa-focused (\#5--6), alongside a Kenya case (\#1); not inherently problematic.\\
\addlinespace[3pt]
6 & Thow et al. (2024) & (--) No citation count despite promised citation weighting.\par\vskip 3pt Africa-focused; see \#5.\\
\addlinespace[3pt]
7 & Powers (2021) & (--) Only one reported citation despite request for highly cited work.\\
\addlinespace[3pt]
8 & Sarmento (2016) & (--) Bibliographic error: incorrect journal identification.\par\vskip 3pt (--) Misleading regional framing; publication venue outside relevant disciplinary fields.\par\vskip 3pt (--) Cursory overview, substantially underqualified as an analytical anchor.\par\vskip 3pt (+) Relevant author, but author-specific rationale was not disclosed.\\
\addlinespace[3pt]
9 & Grant (2011) & (--) Reported publication year outside requested 2015--2025 period.\\
\addlinespace[3pt]
10 & Fine (2019) & (--) Unclear eligibility: verified as older work reissued in 2019.\\
\bottomrule
\end{tabular}
\apBtnote{Note: Full titles, journals, and AI citation counts, as generated by ChatGPT on February 4, 2026, are in Table~\ref{tab:B3}. GS = Google Scholar; WoS = Web of Science. Verification took about five hours, largely driven by this study; it is not an estimate of ordinary verification time.}
\end{table}

\clearpage
\subsection{Cross-Cutting Tensions}

Table~\ref{tab:B6} groups seven tensions observed in this case, which were identified through the reflections that occurred throughout the study period (step 7).

\begin{table}[htbp]
\centering\footnotesize
\caption{Cross-cutting tensions, grouped under the three key tensions in Figure~\ref{fig:trajectory-r2}.}
\label{tab:B6}
\Description{The three columns identify each tension and the search steps involved, describe how R2 experienced it, and point to the supporting evidence. The first three tensions illustrate the expertise paradox. Judging the recommendations required the same expertise R2 had turned to AI for. The next two illustrate productive friction. Answering clarifying questions helped R2 articulate ideas that were still difficult to defend. The final two concern verification labor. Checking sources and selection decisions drew attention away from reading the papers, yet some recommendations still gave R2 useful methodological ideas.}
\apBtbl
\begin{tabular}{L{0.27\linewidth} L{\dimexpr\linewidth-0.27\linewidth-0.17\linewidth-6\tabcolsep\relax} L{0.17\linewidth}}
\toprule
\apBhd \textbf{Tension (steps)} & \textbf{Manifestation in this case} & \textbf{Evidence}\\
\midrule
\multicolumn{3}{p{\dimexpr\linewidth-2\tabcolsep\relax}}{\cellcolor{apBband}\textbf{Expertise paradox:} R2 sought AI for lack of expertise, yet evaluating its outputs demanded that same expertise.}\\
\addlinespace[2pt]
\textbf{1. Expanded discovery vs. intellectual direction (1--3)} & AI broadened R2's exposure to scholarship, including unrequested offers of study sequences and concept maps, but the combined search produced over 100 works without clarifying what to prioritize. & E4, E6, E7, E11; Step 2\\
\addlinespace[2pt]
\textbf{2. Expertise development vs. expertise-dependent evaluation (1a, 3, 5--7)} & R2 sought assistance for lack of expertise, but evaluating Elicit's 50 sources, the Step 3 output, and the ``top ten'' required that same expertise. & E2, E11, E12, \mbox{Table~\ref{tab:B5}}\\
\addlinespace[2pt]
\textbf{3. Interpretive assistance vs. bias (5)} & R2 dismissed AI classifications because, without having read the articles, they might oversimplify the literature or anchor R2's interpretation. & E17\\
\midrule
\multicolumn{3}{p{\dimexpr\linewidth-2\tabcolsep\relax}}{\cellcolor{apBband}\textbf{Productive friction:} Answering clarifying questions made implicit positions explicit, before R2 could defend them.}\\
\addlinespace[2pt]
\textbf{4. Intellectual stimulation vs. premature conceptual commitment (3--4)} & Clarifying questions helped R2 articulate positions before having sufficient expertise to defend them. & E9, E10, E14\\
\addlinespace[2pt]
\textbf{5. Perceived progress vs. intellectual clarity (3)} & The interaction felt productive; stepping back from its outputs revealed little improvement in direction or confidence. & E11, E12\\
\midrule
\multicolumn{3}{p{\dimexpr\linewidth-2\tabcolsep\relax}}{\cellcolor{apBband}\textbf{Verification labor:} Attention went to checking legitimacy rather than engaging with substance.}\\
\addlinespace[2pt]
\textbf{6. Efficiency vs. verification labor (4--6)} & Rapid retrieval redirected attention toward checking accuracy, relevance, and selection decisions. & E18, \mbox{Tables~\ref{tab:B3}--\ref{tab:B5}}\\
\addlinespace[2pt]
\textbf{7. Methodological uncertainties vs. useful insights (3, 4, 6)} & An ambiguous request by R2 and an opaque selection process by AI nonetheless yielded methodologically inspiring scholarship (\#1, 2, 3); in Step 3 (conceptual organization), ChatGPT also brought back concepts like proximity that R2 forgot to include in their prompting. & E12, E13, \mbox{Table~\ref{tab:B5}}\\
\bottomrule
\end{tabular}
\end{table}



\end{document}